\pdfoutput=1
\documentclass[%
 reprint,
 amsmath,amssymb,
 aps,
]{revtex4-2}
\usepackage{xcolor}
\usepackage{graphicx}
\usepackage{dcolumn}
\usepackage{bm}
\usepackage{graphicx}
\usepackage{subcaption}
\usepackage{orcidlink}

\begin{document}

\title{Bayesian evidence and constraints on fermionic dark matter\\ in ultramassive faint blue white dwarfs}

\author{E. H. Rodrigues}
\email{eversonhr@gmail.com}
\affiliation{Divis\~ao de Astrof\'isica (DIAST), Instituto Nacional de Pesquisas Espaciais (INPE), Av. dos Astronautas 1758, Jardim da Granja, S\~ao Jos\'e dos Campos, 12227-010, SP, Brazil}

\author{I. A. Lacerda}%
 \email{isabelle.lacerda@edu.ufes.br}
\affiliation{Programa de Pós-Graduação em Astrofísica, Cosmologia e Gravitação (PPGCosmo) \& Núcleo de Astrofísica e Cosmologia (Cosmo-Ufes), Universidade Federal do Espírito Santo, Avenida Fernando Ferrari 514, Goiabeiras, Vitória, 29075-910, ES, Brazil}%

\author{Geanderson A. Carvalho}
\email{gacarvalho@utfpr.edu.br}
\affiliation{
 Departamento de F\'isica, Universidade Tecnol\'ogica Federal do Paran\'a, Medianeira, PR, Brazil\\
Programa de P\'os-Gradua\c c\~ao em F\'isica e Astronomia, Universidade Tecnol\'ogica Federal do Paran\'a, Jardim das Am\'ericas, 82590-300, Curitiba, PR, Brazil\\
N\'ucleo de Astrof\'isica e Cosmologia (Cosmo-Ufes), Universidade Federal do Esp\'irito Santo, Av. Fernando Ferrari 514, Vit\'oria, 29075-910, ES, Brazil}

\author{Edson Otoniel\,\orcidlink{0000-0001-9929-5977}}
\email{edson.otoniel@ufca.edu.br}
\affiliation{
Instituto de Forma\c{c}\~ao de Educadores,
Universidade Federal do Cariri,
R. Oleg\'ario Emidio de Araujo, s/n,
63260-000, Brejo Santo, CE, Brazil}

\author{Jaziel G. Coelho}
\email{jaziel.coelho@ufes.br}
\affiliation{Departamento de Física \& N\'ucleo de Astrof\'isica e Cosmologia (Cosmo-Ufes), Universidade Federal do Esp\'irito Santo, Av. Fernando Ferrari 514, Vit\'oria, 29075-910, ES, Brazil\\
}%

\date{\today}

\begin{abstract}
Faint blue white dwarfs (FBWDs) include ultramassive and unusually compact objects. Because an admixed dark matter (DM) component makes a white dwarf more compact and raises its surface gravity at fixed mass, we test whether six FBWDs are compatible with such a component. We adopt a general-relativistic two-fluid model composed of conventional baryonic matter and non-interacting fermionic DM particles with a mass of $1\,\mathrm{GeV}/c^2$, coupled only through gravity. Using Bayesian inference, we confront this model with the Gaia-based masses and surface gravities of the six stars, constrain the DM mass fraction, and compare the two-fluid scenario against a purely baryonic model. The $95\%$ upper limits on the DM mass fraction range from $1.88\%$ to $7.92\%$. They arise mainly because each percent of DM lowers the maximum mass by about $0.044\,M_\odot$, so that larger fractions become increasingly incompatible with the observed masses of $1.24$--$1.38\,M_\odot$. The Bayes factors favor the purely baryonic model for all six stars, but only through the Occam penalty: both models fit the data equally well, so this preference depends on the prior range adopted for the DM fraction. Our findings should therefore be interpreted as upper limits on the DM fraction inside FBWDs rather than as evidence for DM. Direct radius measurements and observables sensitive to the stellar interior, such as oscillation frequencies and tidal deformabilities, could separate the effect of the DM fraction from that of the central density.
\end{abstract}

\maketitle

\section{Introduction}

It is estimated that 97\% of the stars in our galaxy will reach the final stage of their evolution and become white dwarfs (WDs) \cite{Fontaine_2001}, compact objects supported against gravitational collapse by electron degeneracy pressure. This is the final stage of stars with initial masses up to $\approx8\,M_\odot$ \citep{Choudhuri_2010}. Electron degeneracy pressure imposes a maximum mass of $\approx1.4\,M_\odot$ \citep{Chandrasekhar_1931}, and the WD mass distribution peaks at $\approx0.6\,M_\odot$ \citep{Kilic_2020}, with radii of $\approx10^4$~km \citep{Choudhuri_2010}.

The WD population has gone through a drastic change in numbers in the last decade, with the Gaia mission being responsible for the greater part of identified candidates \citep{Tremblay_2024} while SDSS provided plenty of the spectroscopic confirmation \citep{Kepler_2019}.

Launched in 2013, the Gaia mission collected full-sky astrometric and photometric data, mapping the Milky Way \citep{GaiaCollab_2016}. Its first data release (DR1), in 2016, included parallaxes for only 6 directly observed WDs and 46 WDs in wide binaries \citep{Tremblay_2017}. This number jumped to about $260\,000$ high-confidence candidates with DR2 in 2018 \citep{Fusillo_2019}, a release that produced the most detailed Hertzsprung--Russell diagram of the local stellar population at the time \citep{GaiaCollab_2018}. With the early third data release (EDR3), in 2020, and the full DR3, in 2022 \citep{GaiaCollab_2021,GaiaCollab_2023}, the number of high-probability WDs exceeded $355\,000$ \citep{Tremblay_2024}.

Studying the Gaia $20$~pc sample, \citet{Hollands_2018} defined colour cuts for selecting WDs in the colour--magnitude diagram and identified 139 WDs in Gaia DR2. \citet{Fusillo_2021} presented a catalogue of WDs in Gaia EDR3, removing objects with unreliable measurements and restricting the sources to the WD locus in the Hertzsprung--Russell diagram; it contains $\simeq359\,000$ high-confidence WD candidates and includes a cross-match with SDSS DR16 spectroscopy.

However, a population of faint objects lies below the main WD sequence. \citet{Scholz_2022} identified a new branch of very faint and anomalously blue objects at $G_{\rm abs} > 14.7 + 4.7\,(G-G_{\rm RP})$, beyond the WD selection cut of \citet{Hollands_2018}. Of the 60 candidates in the Gaia Catalogue of Nearby Stars \citep{GaiaCollab_2021}, \citet{Scholz_2022} confirmed 59 as FBWDs, 47 of which are listed in the catalogue of \citet{Fusillo_2021}.

These faint blue WDs (FBWDs) are rare objects that exhibit relatively high tangential velocities and proper motions compared to standard WDs \citep{Scholz_2022}. This sequence probably contains old and massive WDs \citep{Cheng_2019, Kilic_2021} and is a promising target for studies of IR-faint, or ultracool, and possibly ultramassive WDs \citep{Scholz_2022,Kilic_2020}.

Most of the IR-faint WDs studied by \citet{Kilic_2020} form a well-defined sequence in the colour--magnitude diagram that suggests mixed H/He atmospheres. These objects are often referred to as ultracool, but improved model atmospheres show that they are warmer than previously estimated, with effective temperatures of roughly $3000$--$5600$~K, mostly around $4600$~K, and larger masses \citep{Bergeron_2022}. Several of them may be ultramassive \citep{Bergeron_2022}, with masses above $\sim1.29\,M_\odot$, where general-relativistic effects become important \citep{Althaus_2022}. Such ultramassive objects can be difficult to identify, since their smaller radii make them fainter \citep{Kilic_2021}.

Aside from the standard single-star evolution, the origin of WDs, especially those with atypical properties, has been investigated as a possible double-degenerate merger \citep[see][for example]{Kilic_2018,Cheng_2020,Sousa_2022,Kilic_2022}. However, it is also possible to investigate whether these properties could be related to the presence of DM in those stars. For instance, using several equations of state for ordinary matter, \citet{Leung_2013} studied WDs admixed with non-self-annihilating DM particles, modeled as an ideal degenerate Fermi gas inside the star, and showed that 1 GeV particles can significantly affect the structure of the WD. Under these conditions, the content of DM can reach $\sim 0.1~\text{M}_{\odot}$, reducing the stellar radius to $\sim 3000$ km, about half that of a WD without DM.

According to \citet{Carvalho_2025}, the presence of $0.1$--$10$~GeV fermionic DM particles can lead to a reduction in the maximum mass as the DM fraction increases, resulting in a more compact WD, with masses around $1.3\,M_\odot$ and radii around $500$~km. Consequently, this increased compactness is expected to alter both the gravitational redshift and the $\log g$ of these objects. For example, a $1.3~\text{M}_{\odot}$ WD with a $455$ km radius admixed with DM exhibits a $\log g$ higher by $\approx1.6$~dex, and a gravitational redshift $z_{\rm surf}\approx4\times10^{-3}$, about seven times larger, compared to a standard WD of the same mass.

Many studies that use WDs to constrain DM rely instead on its interactions with ordinary matter. DM captured by scattering off the stellar material heats the star, through the capture and thermalization processes and through the annihilation of the captured particles, so that old, cold WDs in DM-rich environments, such as the globular cluster M4, constrain the scattering cross sections of DM with nucleons and electrons \citep{Bertone_2008,Dasgupta_2019,Bell_2021}. Heavy asymmetric DM that accumulates in a WD can also collapse under its own gravity, which may ignite a type~Ia supernova or form a black hole inside the star \citep{Bramante_2015,Graham_2018,Acevedo_2019,Steigerwald_2022}; the existence of long-lived WDs then constrains such candidates \citep{Graham_2018,Acevedo_2019}. Our test is complementary to these probes: it relies only on the gravitational effect of an admixed component on the equilibrium structure of the star and does not depend on the interaction cross sections or on annihilation.

The peculiar properties of FBWDs, in particular the possibility of ultramassive and more compact objects, motivate the investigation of whether their observed properties are compatible with a DM component. In this work, we explore this hypothesis for six objects belonging to this branch. The WDs are modeled as two fluids interacting solely via gravity, with a distinct equation of state (EoS) for each component, assuming fermionic DM particles of $1\,\mathrm{GeV}/c^2$ neglecting self-interaction. Bayesian analysis is applied to constrain the observationally allowed DM fraction and compare this scenario with a conventional matter model. Bayesian model selection has previously been applied to WDs admixed with an ultralight bosonic scalar field, using stars whose masses were measured both from the gravitational redshift and with electromagnetic methods \citep{CasteloMourelle_2026}. To our knowledge, the present work is the first Bayesian analysis of WDs admixed with fermionic DM and the first Bayesian test of a DM component in FBWDs. We find that the data favor an ordinary WD for all six stars, through the Occam penalty alone, and place $95\%$ upper limits of $1.88$--$7.92\%$ on the DM fraction.

This paper is organized as follows: We detail the theoretical framework presenting the EoS adopted for conventional matter and for DM in Section \ref{sec:II}. In Section \ref{sec:III} we discuss why FBWDs are suitable targets for this test and how a dark component affects their compactness and luminosity. The observational data and the Bayesian methodology are described in Section \ref{sec:IV}. Finally, our results are presented and debated in Section \ref{sec:V}. The conclusions of this research are given in Section \ref{sec:VI}.

\section{Theoretical Framework}\label{sec:II}

Electron degeneracy pressure supports the ordinary matter in a WD against gravitational compression. A fermionic dark component contributes to the gravitational field while satisfying its own condition of hydrostatic equilibrium. We describe this system as a static, spherically symmetric configuration composed of ordinary matter (OM) and DM, adopting the model of \citet{Carvalho_2025}. Both components are treated as perfect fluids coupled through gravity, with rotation and magnetic stresses neglected. Their equations of state are evaluated at zero temperature. For the dark component, we adopt $m_\chi c^2=1\,\mathrm{GeV}$ and neglect DM self-interactions, setting $y=m_\chi/m_I=0$, where $m_I$ is the energy scale of the interaction \citep{Narain_2006}. Throughout this section, $P_i$ and $\epsilon_i$ denote the pressure and energy density of component $i\in\{\mathrm{OM},\mathrm{DM}\}$, with $G$, $c$, and $\hbar$ retained explicitly.

For the ordinary component, we consider a gas of ions and degenerate electrons. Electron degeneracy supplies the pressure, while the ions contribute their rest energy. For an electron Fermi momentum $p_{F,e}$, the single-particle energy and number density are
\begin{equation}
 E_e(p)=\sqrt{p^2c^2+m_e^2c^4},\qquad
 n_e=\frac{p_{F,e}^3}{3\pi^2\hbar^3},
 \label{eq:th_electron_definitions}
\end{equation}
where $m_e$ and $n_e$ are the electron mass and number density. For spin degeneracy two, the pressure and energy density are
\begin{align}
 P_{\rm OM}(p_{F,e})
 &=\frac{1}{3\pi^2\hbar^3}
   \int_0^{p_{F,e}}\frac{c^2p^4}{E_e(p)}\,dp,
 \label{eq:th_eos_om_pressure}\\
 \epsilon_{\rm OM}(p_{F,e})
 &=\mu_e m_uc^2 n_e+
   \frac{1}{\pi^2\hbar^3}\int_0^{p_{F,e}}E_e(p)p^2\,dp.
 \label{eq:th_eos_om_energy}
\end{align}
For the ionic composition, we adopt $\mu_e=A/Z=2$, where $A$ and $Z$ are the mass and atomic numbers. Here $m_u$ is the atomic mass unit, which approximates the rest mass per nucleon of the ions. The electron integral includes the electron rest energy. Coulomb corrections, thermal contributions, and changes in composition induced by nuclear reactions are omitted.

For DM, we adopt a degenerate gas of non-interacting fermions with spin $1/2$. Its pressure and energy density, expressed in terms of the Fermi momentum $p_{F,\chi}$, are
\begin{align}
 P_{\rm DM}(p_{F,\chi})
 &=\frac{1}{3\pi^2\hbar^3}
 \int_0^{p_{F,\chi}}\frac{c^2p^4}{\sqrt{p^2c^2+m_\chi^2c^4}}\,dp,
 \label{eq:th_eos_dm_pressure}\\
 \epsilon_{\rm DM}(p_{F,\chi})
 &=\frac{1}{\pi^2\hbar^3}
 \int_0^{p_{F,\chi}}\sqrt{p^2c^2+m_\chi^2c^4}\,p^2\,dp.
 \label{eq:th_eos_dm_energy}
\end{align}
Defining $\eta_\chi=p_{F,\chi}/(m_\chi c)$, these expressions can also be written as
\begin{align}
 P_{\rm DM}
 &=\frac{m_\chi^4c^5}{24\pi^2\hbar^3}
 \left[\eta_\chi(2\eta_\chi^2-3)\sqrt{1+\eta_\chi^2}
       +3\operatorname{arsinh}\eta_\chi\right],
 \label{eq:th_dm_closed_pressure}\\
 \epsilon_{\rm DM}
 &=\frac{m_\chi^4c^5}{8\pi^2\hbar^3}
 \left[\eta_\chi(2\eta_\chi^2+1)\sqrt{1+\eta_\chi^2}
       -\operatorname{arsinh}\eta_\chi\right].
 \label{eq:th_dm_closed_energy}
\end{align}
Unlike the dark component, ordinary matter also includes the rest energy of the ions through the first term in Eq.~\eqref{eq:th_eos_om_energy}.

In hydrostatic equilibrium, the pressure gradient in a WD balances its gravitational attraction. Each component satisfies its own equation of hydrostatic equilibrium in the gravitational field generated by both fluids. In general relativity, the static, spherically symmetric geometry is described by the line element
\begin{equation}
 ds^2=e^{2\Phi(r)}c^2dt^2-
 \left[1-\frac{2Gm(r)}{rc^2}\right]^{-1}dr^2-r^2d\Omega^2,
 \label{eq:th_metric}
\end{equation}
where $r$ is the areal radius, $\Phi$ is the gravitational potential appearing in the metric, and $d\Omega^2=d\theta^2+\sin^2\theta\,d\varphi^2$. The enclosed gravitational mass and total pressure are
\begin{equation}
 \begin{gathered}
 m(r)=m_{\rm OM}(r)+m_{\rm DM}(r),\\
 P_{\rm tot}(r)=P_{\rm OM}(r)+P_{\rm DM}(r).
 \end{gathered}
 \label{eq:th_totals}
\end{equation}
Hydrostatic equilibrium is then governed by
\begin{align}
 \frac{dP_i}{dr}
 &=-\frac{G}{c^2}(\epsilon_i+P_i)
 \frac{m+4\pi r^3P_{\rm tot}/c^2}
 {r^2[1-2Gm/(rc^2)]},\label{eq:th_tov_i}\\
 \frac{dm_i}{dr}&=4\pi r^2\frac{\epsilon_i}{c^2}.
 \label{eq:th_mass_i}
\end{align}
Applying Eqs.~\eqref{eq:th_tov_i} and~\eqref{eq:th_mass_i} to OM and DM gives four coupled differential equations for the radial pressure and mass profiles, closed by the equations of state above.

To construct a stellar configuration, the pressure and mass equations are supplemented by regular central conditions,
\begin{equation}
 m_{\rm OM}(0)=m_{\rm DM}(0)=0,\qquad
 P_i(0)=P_{i,c},
 \label{eq:th_central_conditions}
\end{equation}
with finite central pressures. The equations are integrated outward until the pressure of each component vanishes. Their respective surfaces are defined by $P_i(R_i)=0$; the two radii need not coincide. Outside its own surface, a component has vanishing pressure and energy density and constant enclosed mass. Thus,
\begin{equation}
 \begin{gathered}
 M_i=m_i(R_i),\qquad M_{\rm tot}=M_{\rm OM}+M_{\rm DM},\\
 R_{\rm out}=\max(R_{\rm OM},R_{\rm DM}).
 \end{gathered}
 \label{eq:th_surfaces}
\end{equation}
Here $R_{\rm OM}$ denotes the radius of ordinary matter, whereas $R_{\rm out}$ encloses both components.

The quantities compared with the observations are the total mass, $M_{\rm th}=M_{\rm tot}$, and the surface gravity measured by a static observer at the outer surface \citep{Potekhin_2014},
\begin{equation}
 g=\frac{GM_{\rm tot}}{R_{\rm out}^2}\left(1-\frac{2GM_{\rm tot}}{R_{\rm out}c^2}\right)^{-1/2},
 \label{eq:th_logg}
\end{equation}
with $\log g_{\rm th}=\log_{10}[g/(\mathrm{cm\,s^{-2}})]$. For $m_\chi=1\,\mathrm{GeV}/c^2$, the dark component forms a core of radius $\lesssim100$~km, well inside the ordinary matter, so that $R_{\rm out}=R_{\rm OM}$ in the models considered here. For WDs with $M\lesssim1.4\,M_\odot$ and $\log g\lesssim9.6$, $2GM/(Rc^2)\lesssim2\times10^{-3}$, and the relativistic factor changes $\log g$ by less than $0.001$~dex, far below the observational uncertainties.\par

To connect the equilibrium configurations with the Bayesian analysis, we define the central electron parameter
\begin{equation}
 x_0=\frac{p_{F,e}(0)}{m_ec}
     =\frac{\hbar k_{F,e}(0)}{m_ec},
 \label{eq:th_x0}
\end{equation}
where $k_{F,e}=p_{F,e}/\hbar$ is the Fermi wave number. In natural units, $x_0=k_{F,e}(0)/m_e$. The DM fraction is defined by
\begin{equation}
 f_{\rm DM}=\frac{M_{\rm DM}}{M_{\rm tot}}.
 \label{eq:th_fraction}
\end{equation}
Because $f_{\rm DM}$ depends on the integrated masses, it differs from the central parameter $\eta_{\chi,c}$. For each pair $(x_0,f_{\rm DM})$, $\eta_{\chi,c}$ is therefore not a free parameter: it is found by a numerical root search over the central DM density, such that the integrated configuration has $M_{\rm DM}/M_{\rm tot}=f_{\rm DM}$.

In the absence of DM, these equations reduce to those of a WD composed solely of ordinary matter. Hydrostatic solutions alone do not establish dynamical stability, and the idealized equations of state omit effects that become important at high densities, such as electron captures by nuclei; they are discussed in Secs.~\ref{sec:V_density} and~\ref{sec:V_origin}, respectively.

\section{Faint blue WDs as probes of dark matter} \label{sec:III}

The possibility of ultramassive objects in the FBWD branch makes these stars natural targets to test whether a WD may contain a dark component. An admixed DM core lowers the maximum mass that a WD can reach \citep{Leung_2013,Carvalho_2025,Sahoo_2026}, so the most massive objects leave the least room for such a component.

FBWDs are also likely to be old objects. Their tangential velocities are relatively high compared with the full $100$~pc sample \citep{Scholz_2022}, and transverse velocities serve as a dynamical age indicator for massive WDs \citep{Cheng_2019}. Model-atmosphere analyses of IR-faint WDs point in the same direction. The massive ($M\geq1\,M_\odot$) objects analyzed by \citet{Bergeron_2022} have cooling ages between about $3.6$ and $6.9$~Gyr, and a group of the ultramassive ones has already entered the Debye cooling phase \citep{Bergeron_2022}, the rapid cooling that follows the crystallization of the core in very cool WDs \citep{Althaus_2010}.

These old stars have therefore been immersed in the Galactic DM halo, as WDs, for several gigayears. DM particles that scatter off the stellar material can be gravitationally captured and accumulate in the star \citep{Bertone_2008,Hooper_2010}. If they do not annihilate, as for asymmetric DM, the captured population grows with time, so that the amount collected depends on the age of the WD \citep{Bramante_2015,Bell_2024}. The captured particles then thermalize at the center of the star, a process that is especially fast when the core has crystallized \citep{Bell_2024}, as in the Debye-phase WDs mentioned above. For GeV fermions and typical Galactic DM densities, however, capture after the formation of the star cannot build dark cores with the masses considered here \citep{Leung_2013}; we return to this point in Sec.~\ref{sec:V_limits}. The acquisition of DM is therefore not addressed in this work. Our analysis tests only whether the observed masses and surface gravities are structurally compatible with an admixed dark component, whatever its origin.

A complete description of the observed FBWD sequence requires model atmospheres; in particular, the IR-faint WDs likely have mixed H/He atmospheres \citep{Kilic_2020}. Our two-fluid hydrostatic model addresses a different question, namely whether the masses and surface gravities of these stars are structurally compatible with a dark component. At fixed mass, an admixed fermionic DM core makes the star more compact, reducing its radius and raising its surface gravity \citep{Leung_2013,Carvalho_2025}. The bolometric luminosity of a star of radius $R$ and effective temperature $T_{\rm eff}$ is $L=4\pi R^2\sigma_{\rm SB}T_{\rm eff}^4$, where $\sigma_{\rm SB}$ is the Stefan--Boltzmann constant \citep{Choudhuri_2010}. The same factor $4\pi R^2$ enters the photometric determination of WD parameters, in which the stellar flux is $4\pi R^2$ times the emergent model-atmosphere flux at the given $T_{\rm eff}$ and $\log g$ \citep{Fusillo_2021}. At fixed effective temperature, a smaller radius therefore implies a fainter star, so a dark component would add to the faintness already caused by the small radii of ultramassive WDs \citep{Kilic_2021}. The effect is large for ultramassive WDs. In our model (Sec.~\ref{sec:II}), adding $1\%$ of DM at fixed mass reduces the radius by $12\%$ at $1.24\,M_\odot$ and by $17\%$ at $1.29\,M_\odot$, which at the same $T_{\rm eff}$ makes the star fainter by $0.28$ and $0.41$ bolometric magnitudes; for $2\%$ of DM, the reductions are $26\%$ and $41\%$, or $0.66$ and $1.14$~mag. The change grows steeply toward the maximum mass, reaching $39\%$ at $1.35\,M_\odot$ for $1\%$ of DM, so the most massive objects are the most sensitive to a dark component. It is also much larger than the thermal change of the radius discussed below. These numbers compare configurations of equal mass, whereas the catalogue masses are themselves derived from a mass--radius relation without DM (Sec.~\ref{sec:IV}).

A zero-temperature description of the ordinary matter suffices for this structural question. For the posterior medians of $x_0$ in Table~\ref{tab:model_probabilities}, the central electron Fermi temperature, $T_{\rm F}=m_ec^2\big(\sqrt{1+x_0^2}-1\big)/k_{\rm B}$, is $(4$--$10)\times10^{10}\,\mathrm{K}$, far above the central temperatures of WDs, $\sim10^{6}$--$10^{8}\,\mathrm{K}$. The mechanical structure is therefore nearly independent of the thermal one, and a WD cools at almost constant radius \citep{Althaus_2010}. In the cooling sequences of \citet{Bedard_2020}, for instance, the radius of a $1.3\,M_\odot$ WD changes by at most about $3\%$ between $T_{\rm eff}=4000$ and $40\,000\,\mathrm{K}$.

\section{Observational Data and Bayesian Methodology}\label{sec:IV}

Bayesian inference provides a framework to estimate model parameters and to compare different models. In this approach, the information available before considering the data is encoded in a prior distribution, while the statistical connection between the model predictions and the observations is described by the likelihood. The combination of these two quantities gives the posterior distribution through Bayes' theorem,

\begin{equation}
p(\boldsymbol{\theta} \mid \mathcal{D}, \mathcal{M})
=
\frac{
\mathcal{L}(\mathcal{D} \mid \boldsymbol{\theta}, \mathcal{M})
\,\pi(\boldsymbol{\theta} \mid \mathcal{M})
}{
\mathcal{Z}(\mathcal{D} \mid \mathcal{M})
},
\label{eq:bayes_theorem}
\end{equation}
where $\boldsymbol{\theta}$ denotes the model parameters, $\mathcal{D}$ represents the observational data, and $\mathcal{M}$ is the model under consideration \citep{Sivia_2006,Trotta_2008,Gelman_2013}.

The prior distribution, $\pi(\boldsymbol{\theta} \mid \mathcal{M})$, describes the probability assigned to the model parameters before the data are taken into account. Its support and shape determine how the allowed parameter space is weighted. A uniform prior assigns equal probability to equal additive intervals of a parameter, whereas a log-uniform prior assigns equal probability to equal intervals of its logarithm.

Independent priors were assigned to the two inferred parameters. For the central Fermi-momentum  parameter, we adopted a log-uniform prior,
\begin{equation}
\pi(x_0)=
\frac{1}
{x_0\ln(x_{0,\max}/x_{0,\min})},
\label{eq:prior_x0}
\end{equation}
with $x_{0,\min}=0.3$ and $x_{0,\max}=100$, and zero density outside this interval. The same prior on $x_0$ is used for the null and DM models.

The logarithmic prior is motivated by the fact that $x_0$ is positive and directly related to the central density. A uniform prior in $x_0$ would assign comparatively more prior probability to the high-$x_0$ region than a log-uniform prior, which weights equal multiplicative intervals equally. For $\mu_e=2$, the relation between $x_0$ and the central ordinary-matter mass density, $\rho_c$, can be written approximately as
\begin{equation}
\begin{split}
\rho_c &\simeq
\frac{\mu_e m_u}{3\pi^2\hbar^3}
\left(m_e c x_0\right)^3 \\
&\simeq
1.95\times10^{6}x_0^3\,
\mathrm{g\,cm^{-3}}.
\end{split}
\label{eq:rho_x0}
\end{equation}
Since $\rho_c\propto x_0^3$, a log-uniform prior in $x_0$ also corresponds to a log-uniform weighting of the central density, $\pi(\rho_c)\propto 1/\rho_c$. The interval $0.3\leq x_0\leq100$ corresponds approximately to
$5.3\times10^{4}\lesssim\rho_c\lesssim2.0\times10^{12}\,\mathrm{g\,cm^{-3}}$,
spanning about $7.6$ orders of magnitude in central density. This broad computational interval is not a stability condition, and its upper boundary should not be interpreted as the maximum physical density of a stable carbon--oxygen WD. At sufficiently high densities, electron captures, inverse beta decay, Coulomb corrections, and nuclear processes may become relevant \citep{Hamada_1961,Rotondo_2011,Chamel_2015}.

For the dark-matter mass fraction, we adopted a uniform prior,
\begin{equation}
\pi(f)=\frac{1}{f_{\max}-f_{\min}},
\label{eq:prior_f}
\end{equation}
with $f_{\min}=0$ and $f_{\max}=0.30$, for $0\leq f\leq f_{\max}$, and zero density outside this interval, where $f\equiv f_{\rm DM}=M_{\rm DM}/M_{\rm tot}$. This prior allows configurations arbitrarily close to the no-DM limit. The exact case $f_{\rm DM}=0$ is also evaluated as the separate null model. The plotted ranges of the posterior distributions and colour scales do not define $f_{\max}$. Previous calculations have shown that, for $m_\chi=1\,\mathrm{GeV}/c^2$, fermionic dark-matter cores with masses of order $0.1\,M_{\odot}$ can significantly modify the structure of a WD \citep{Leung_2013,Carvalho_2025}. \citet{Leung_2013} found that, for this particle mass, the dark core can be as massive as about $0.1\,M_\odot$, which is less than $10\%$ of the masses of the objects analyzed here; $f_{\max}=0.30$ is therefore a deliberately generous bound. It is also wide enough for the posterior distributions, including their outer credible regions, to lie well inside the prior range. This is not the case for $f_{\max}=0.15$, for which the tails of the broadest posteriors reach the prior boundary (Sec.~\ref{sec:V_comparison}).

The likelihood, $\mathcal{L}(\mathcal{D} \mid \boldsymbol{\theta}, \mathcal{M})$, quantifies how well a given set of parameters reproduces the observations. In the present analysis, each Bayesian inference is performed for an individual star. The data vector is therefore composed of the observed stellar mass and surface gravity of that object,

\begin{equation}
\mathcal{D}_{\rm star} =
\{M_{\rm obs}, \log g_{\rm obs}\},
\end{equation}
while the model predicts the corresponding quantities $M_{\rm th}(\boldsymbol{\theta})$ and $\log g_{\rm th}(\boldsymbol{\theta})$, defined in Sec.~\ref{sec:II}.

The values of $M_{\rm obs}$ and $\log g_{\rm obs}$, with their uncertainties $\sigma_M$ and $\sigma_{\log g}$, are taken from the catalogue of \citet{Fusillo_2021}. Our sample of IR-faint WDs was constructed by crossmatching the targets of \citet{Scholz_2022} with this catalogue and restricting the selection to the sources with the lowest uncertainties: we retain the sources with $\sigma_M<0.2\,M_\odot$ and $\sigma_{\log g}<0.3$, whereas the remaining candidates have $\sigma_M=0.22$--$0.56\,M_\odot$. This yields six objects, with masses from $1.24$ to $1.38\,M_\odot$ and $\log g$ between $9.13$ and $9.55$, listed in Table~\ref{tab:observed_sample}.

\begin{table}[b]
    \renewcommand{\arraystretch}{1.35}
    \centering
    \caption{Observed sample. The masses and surface gravities, with their $1\sigma$ uncertainties, are the catalogue values of \citet{Fusillo_2021}. The labels abbreviate the Gaia EDR3 source identifiers and are used throughout the paper.}
    \label{tab:observed_sample}
    \begin{tabular}{llcc}
        \hline\hline
        Label & Gaia EDR3 source & $M\,(M_\odot)$ & $\log g$ \\
        \hline
        G1643 & 1643819327188791040 & $1.271\pm0.051$ & $9.223\pm0.160$ \\
        G1752 & 1752749696502929408 & $1.240\pm0.103$ & $9.131\pm0.281$ \\
        G4348 & 4348098485293072128 & $1.294\pm0.023$ & $9.301\pm0.079$ \\
        G4537 & 4537112917888780416 & $1.319\pm0.115$ & $9.385\pm0.296$ \\
        G4678 & 4678027595110360832 & $1.378\pm0.124$ & $9.554\pm0.246$ \\
        G6347 & 6347532750875099392 & $1.352\pm0.087$ & $9.488\pm0.209$ \\
        \hline\hline
    \end{tabular}
\end{table}

For a given set of parameters $\boldsymbol{\theta}=(x_0,f)$, we define the normalized residuals

\begin{equation}
r_M =
\frac{M_{\rm obs}-M_{\rm th}(\boldsymbol{\theta})}{\sigma_M},
\qquad
r_{\log g} =
\frac{\log g_{\rm obs}-\log g_{\rm th}(\boldsymbol{\theta})}{\sigma_{\log g}}.
\end{equation}
Treating the errors in $M$ and $\log g$ as independent, we write the log-likelihood for each star as a sum of Student-$t$ terms,

\begin{equation}
\begin{split}
\ln \mathcal{L}_{t} &
=
\sum_{q=M,\log g}
\Bigg[
\ln \Gamma\left(\frac{\nu+1}{2}\right)
-\ln \Gamma\left(\frac{\nu}{2}\right)
-\frac{1}{2}\ln(\nu\pi)
\\
&
-\ln \sigma_q
-\frac{\nu+1}{2}
\ln\left(
1+\frac{r_q^2}{\nu}
\right)
\Bigg],
\end{split}
\end{equation}
where $\nu$ is the number of degrees of freedom and $q$ denotes each observable. In the limit $\nu \rightarrow \infty$, the Student-$t$ likelihood approaches the Gaussian likelihood, which penalizes residuals quadratically and therefore strongly suppresses any configuration that misses an observable by several times its quoted uncertainty. For finite $\nu$, however, the distribution has heavier tails, so large residuals are penalized less severely than in the Gaussian case \citep{Gelman_2013,Feeney_2018}. Because the evidence, Eq.~\eqref{eq:evidence}, averages the likelihood over the prior, this choice also affects model comparison: heavier tails penalize configurations with large residuals less severely, which tends to move Bayes factors toward unity, that is, to weaken the preference for either model \citep{Feeney_2018}.

In this work, the Student-$t$ likelihood with $\nu=4$ is adopted as an error model for the observables of a single star. This is relevant because both $M$ and $\log g$ are derived quantities and may depend on models or assumptions: they are obtained by fitting Gaia photometry and parallaxes with model atmospheres, and the mass follows from a theoretical mass--radius relation \citep{Fusillo_2021,Bedard_2020,Bergeron_2019}. Their quoted uncertainties may therefore not include all systematic contributions, and the heavier tails of the Student-$t$ likelihood prevent residuals caused by such unaccounted errors from dominating the inference \citep{Lange_1989,Gelman_2013}. In the catalogue of \citet{Fusillo_2021}, only $T_{\rm eff}$ and $\log g$ are fitted, and the mass is fully determined by them through the evolutionary sequences of \citet{Bedard_2020}. The catalogue provides the individual uncertainties of $M$ and $\log g$, which we use as independent errors in the likelihood above. The quoted uncertainties enter as the scale parameters of the Student-$t$ distributions. We use this likelihood throughout the inference discussed below.

The posterior distribution, $p(\boldsymbol{\theta} \mid \mathcal{D}, \mathcal{M})$ in Eq.~\eqref{eq:bayes_theorem}, contains the updated information about the parameters after the data have been included. Within the DM model, $x_0$, the central electron Fermi-momentum parameter of ordinary matter, and $f_{\rm DM}$ are inferred jointly. Both the observed mass and surface gravity constrain this parameter pair. The one-dimensional posterior distributions presented below summarize this joint inference.

The normalization constant $\mathcal{Z}(\mathcal{D} \mid \mathcal{M})$ in Eq.~\eqref{eq:bayes_theorem}, also called the Bayesian evidence or marginal likelihood, is given by

\begin{equation}
\mathcal{Z}(\mathcal{D} \mid \mathcal{M})
=
\int
\mathcal{L}(\mathcal{D} \mid \boldsymbol{\theta}, \mathcal{M})
\pi(\boldsymbol{\theta} \mid \mathcal{M})
d\boldsymbol{\theta}.
\label{eq:evidence}
\end{equation}

Although the evidence acts as a normalization factor in parameter estimation, it plays an important role in model comparison. For two different models, $\mathcal{M}_{1}$ and $\mathcal{M}_{2}$, their relative support from the data can be quantified through the Bayes factor,

\begin{equation}
B_{12}
=
\frac{
\mathcal{Z}(\mathcal{D} \mid \mathcal{M}_{1})
}{
\mathcal{Z}(\mathcal{D} \mid \mathcal{M}_{2})
}.
\label{eq:bayes_factor}
\end{equation}

Values of $B_{12}>1$ indicate that the data favor model $\mathcal{M}_{1}$ over model $\mathcal{M}_{2}$, whereas $B_{12}<1$ indicates a preference for $\mathcal{M}_{2}$.

In the present analysis, we compare two physical scenarios. The null model, $\mathcal{M}_{0}$, represents a standard WD composed only of ordinary stellar matter, corresponding to a vanishing dark-matter fraction, $f_{\rm DM}=0$. The alternative model, $\mathcal{M}_{\rm DM}$, describes a WD admixed with fermionic DM, in which $f_{\rm DM}$ is allowed to vary together with the central Fermi-momentum parameter $x_0$. The Bayes factor is therefore written as

\begin{equation}
B_{\rm DM,0}
=
\frac{
\mathcal{Z}(\mathcal{D}\mid\mathcal{M}_{\rm DM})
}{
\mathcal{Z}(\mathcal{D}\mid\mathcal{M}_{0})
},
\end{equation}

such that $B_{\rm DM,0}>1$ favors the dark-matter-admixed configuration, whereas $B_{\rm DM,0}<1$ favors the standard white-dwarf scenario. Equivalently, we report $\ln B_{\rm DM,0}$, for which positive values indicate support for the dark-matter model and negative values indicate support for the null model.

The posterior distributions and the evidences of both models were computed with the dynamic nested-sampling algorithm \citep{Skilling_2006,Higson_2019}, as implemented in the \textsc{dynesty} package, version 2.1.5 \citep{Speagle_2020,Koposov_dynesty}. Nested sampling evaluates the evidence integral, Eq.~\eqref{eq:evidence}, by following a set of live points drawn from the prior as they move toward regions of increasing likelihood; the discarded points, weighted by the prior volume they represent, provide the posterior samples. The dynamic variant then adds further samples where the posterior mass is concentrated. Each model was sampled separately for every star, with $1000$ live points, multi-ellipsoidal bounds on the likelihood-constrained prior, and random-walk proposals of at least $100$ steps. The runs used the default stopping criteria of \textsc{dynesty}, with a budget of $5\times10^5$ likelihood evaluations per model. The runs of $\mathcal{M}_0$ terminated before reaching this budget, whereas those of $\mathcal{M}_{\rm DM}$ stopped at it; in all cases, however, the estimated contribution of the unexplored prior volume to $\ln\mathcal{Z}$ is below $3\times10^{-4}$, so the evidence integrals are converged. Each run of $\mathcal{M}_{\rm DM}$ produced about $9.1\times10^3$ weighted samples, with effective sample sizes between $3.9\times10^3$ and $4.5\times10^3$. The uncertainty of $\ln B_{\rm DM,0}$ combines in quadrature the statistical uncertainties of the two evidences estimated by \textsc{dynesty}, and lies between $0.07$ and $0.13$. All posterior summaries, including medians, credible intervals, and upper limits, are computed from the weighted samples.

The parameter estimates, Bayesian evidences, Bayes factors, and corresponding favored scenarios are presented in the next section. We also investigate how the inferred parameters affect the macroscopic properties of the WDs.

\section{Results and Discussion}\label{sec:V}

We first examine the constraints obtained for $f_{\rm DM}$ and $x_0$, and then discuss their implications for the stellar configurations and for the comparison with ordinary WDs. The results presented here correspond to a fermionic dark component with particle mass $m_\chi=1\,\mathrm{GeV}/c^2$ and no self-interaction, $y=0$.

The Bayesian model comparison favors the standard white-dwarf scenario for all six objects. Assuming equal prior probabilities for the two models, the posterior probability of the DM-admixed model, $P(\mathcal{M}_{\rm DM}\mid\mathcal{D})$, ranges from $3.9\%$ to $11.1\%$. The individual values are listed in Table~\ref{tab:model_probabilities}, together with the other results for each object. This preference emerges even though the two descriptions achieve nearly the same best-fit likelihoods, as we discuss below. The distinction is relevant to the interpretation of the parameter estimates: a small dark component may be accommodated by the observations without improving their description sufficiently to favor the admixed model.

\begin{table*}[t]
    \renewcommand{\arraystretch}{1.35}
    \centering
    \caption{Results for the six WDs. For $x_0$, the posterior median is given with the $16$th and $84$th percentiles, and $f_{\rm DM}^{95\%}$ is the $95\%$ upper limit on the DM fraction; both are conditional on $\mathcal{M}_{\rm DM}$. $\Delta\ln\mathcal{L}_{\rm best}$ is the best sampled log-likelihood of $\mathcal{M}_{\rm DM}$ minus that of $\mathcal{M}_0$; values smaller than $10^{-3}$ in absolute value are shown as $0.000$. $\ln B_{\rm DM,0}$ is given with its numerical uncertainty, and $P(\mathcal{M}_{\rm DM}\mid\mathcal{D})$ assumes equal prior probabilities for the two models. Both $f_{\rm DM}^{95\%}$ and $P(\mathcal{M}_{\rm DM}\mid\mathcal{D})$ are given in percent.}
    \label{tab:model_probabilities}
    \begin{tabular}{l@{\hspace{20pt}}c@{\hspace{20pt}}c@{\hspace{20pt}}c@{\hspace{20pt}}c@{\hspace{20pt}}c}
        \hline\hline
        Label & $x_0$ & $f_{\rm DM}^{95\%}$ & $\Delta\ln\mathcal{L}_{\rm best}$ & $\ln B_{\rm DM,0}$ & $P(\mathcal{M}_{\rm DM}\mid\mathcal{D})$ \\
        \hline
        G1643 & $10.43^{+7.88}_{-3.86}$ & $3.86$ & $0.025$ & $-2.66\pm0.09$ & $6.5$ \\
        G1752 & $14.42^{+17.00}_{-7.51}$ & $7.92$ & $0.007$ & $-2.08\pm0.07$ & $11.1$ \\
        G4348 & $8.36^{+3.32}_{-1.73}$ & $1.88$ & $0.118$ & $-3.19\pm0.13$ & $3.9$ \\
        G4537 & $16.29^{+15.38}_{-7.43}$ & $6.97$ & $0.003$ & $-2.41\pm0.07$ & $8.2$ \\
        G4678 & $17.43^{+15.35}_{-7.04}$ & $7.08$ & $0.000$ & $-2.57\pm0.07$ & $7.1$ \\
        G6347 & $14.41^{+11.26}_{-5.14}$ & $5.19$ & $0.000$ & $-2.64\pm0.07$ & $6.7$ \\
        \hline\hline
    \end{tabular}
\end{table*}

\subsection{Upper limits on the DM fraction}\label{sec:V_limits}

\begin{figure*}[t]
    \centering
    \includegraphics[width=\textwidth]{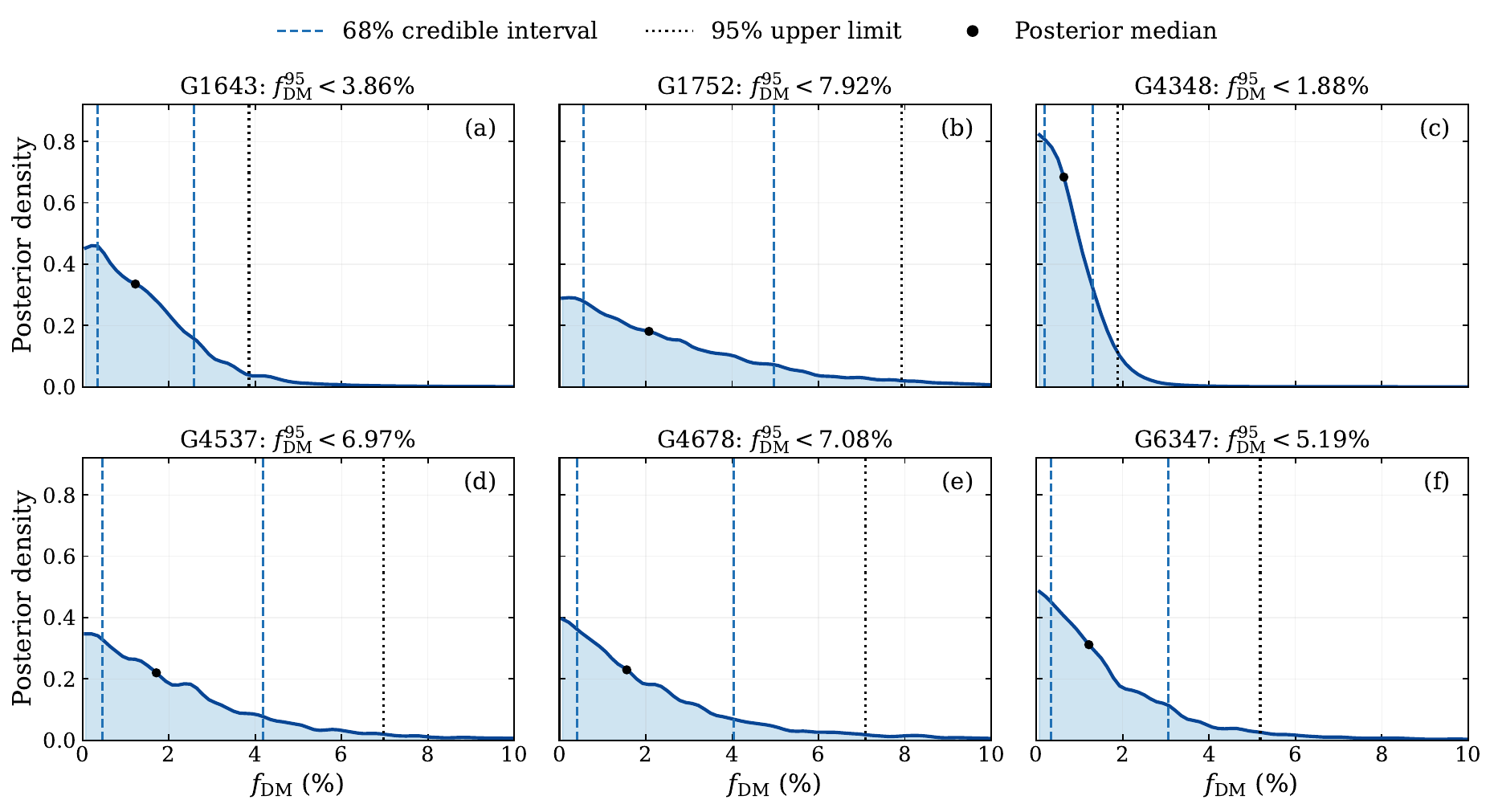}
    \caption{Posterior distributions of $f_{\rm DM}$ obtained from the joint inference of $(x_0,f_{\rm DM})$ for (a) G1643, (b) G1752, (c) G4348, (d) G4537, (e) G4678, and (f) G6347. Dashed lines bracket the central $68\%$ credible intervals, black points mark the posterior medians, and dotted lines indicate the $95\%$ upper limits. These limits are conditional on $\mathcal{M}_{\rm DM}$.}
    \label{fig:fdm_posteriors}
\end{figure*}

Within $\mathcal{M}_{\rm DM}$, the posterior distributions concentrate at small DM fractions, with progressively less probability assigned to configurations containing a larger dark component. Figure~\ref{fig:fdm_posteriors} shows this behavior for all six objects. Their $95\%$ upper limits, listed in Table~\ref{tab:model_probabilities}, range from $1.88\%$ for G4348 to $7.92\%$ for G1752. The distributions are asymmetric and have their highest densities near the no-DM boundary, so upper limits provide a more useful characterization of the results than the posterior medians alone. In particular, a positive median is expected for a continuous distribution restricted to nonnegative fractions and does not establish a preference for a nonzero dark component.
These upper limits are separate constraints for each star, obtained from its own mass and surface gravity within the adopted particle model. They bound the dark component that each object may contain and should not be read as a DM fraction typical of, or averaged over, the white-dwarf population.

\begin{figure*}[t]
    \centering
    \includegraphics[width=\textwidth]{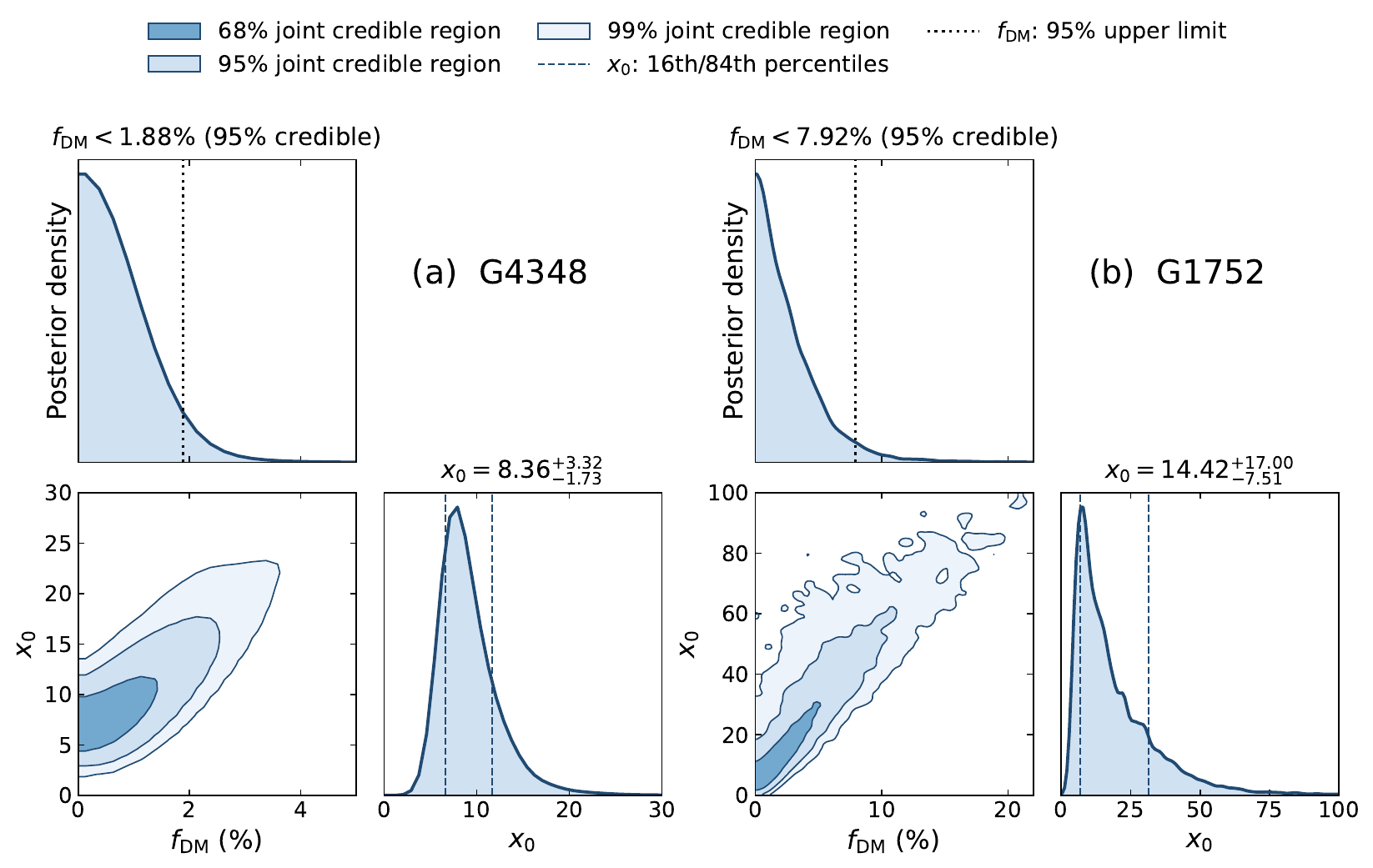}
    \caption{Joint posterior distributions of $(x_0,f_{\rm DM})$ for (a) G4348, the object with the smallest observational uncertainties, and (b) G1752, the object with the broadest $f_{\rm DM}$ posterior in the sample. Shaded contours enclose $68\%$, $95\%$, and $99\%$ of the joint posterior probability. The one-dimensional panels show the individual posterior distributions. Dashed lines mark the $16$th and $84$th percentiles of $x_0$, and dotted lines mark the $95\%$ upper limits on $f_{\rm DM}$. Both panels use the same binning and smoothing; the axis ranges of panel (b) are wider so that its full $99\%$ region is displayed.}
    \label{fig:corners}
\end{figure*}

The width of these distributions varies with the precision of the stellar observables. Gaia EDR3 4348098485293072128, hereafter G4348, has the smallest uncertainties in both mass and surface gravity, $\sigma_M=0.023\,M_\odot$ and $\sigma_{\log g}=0.079$. Its corner plot, shown in Fig.~\ref{fig:corners}(a), yields
\begin{equation}
\begin{split}
x_0&=8.36^{+3.32}_{-1.73},\\
f_{\rm DM}&<1.88\%\qquad(95\%\ \mathrm{credibility}),
\end{split}
\label{eq:G4348_constraints}
\end{equation}
where the estimate of $x_0$ gives the median and the $16$th and $84$th percentiles. In comparison, G1752 has $\sigma_M=0.103\,M_\odot$ and $\sigma_{\log g}=0.281$, and permits a substantially broader range of fractions. Its corner plot, shown in Fig.~\ref{fig:corners}(b), gives $x_0=14.42^{+17.00}_{-7.51}$ and $f_{\rm DM}<7.92\%$, with a joint distribution that extends along the same correlated direction to considerably larger values of both parameters. For a given discrepancy between a model prediction and a measurement, smaller uncertainties increase the standardized residuals and reduce the relative likelihood of that configuration. The more precise observations of G4348 consequently restrict the range of stellar interiors that can reproduce both observables, consistently with its tighter upper limit.

The small fractions allowed by our analysis are, in fact, what should be expected for WDs. A first reason concerns how a WD could acquire a dark component. Capture of DM by a compact star after its formation cannot build dark cores of the masses relevant for GeV fermions within a cosmological time, unless the star is embedded in a region of ultra-high DM density \citep{Leung_2013}. A massive core must instead be trapped while the progenitor forms, and a dark core of $\sim10^{-2}\,M_\odot$ then requires a protostellar cloud with a DM-to-ordinary-matter mass ratio of at least $\sim10^{-2}$, a condition attainable only in DM-rich environments such as halo centers \citep{Leung_2013}. Neutron-star (NS) studies, in which DM accumulation has been examined in more detail, reach the same conclusion. For a prototypical weakly interacting candidate, the DM accreted over a NS lifetime of $\sim10\,\mathrm{Gyr}$ does not significantly exceed $\sim10^{-10}\,M_\odot$ \citep{Ellis_2018}, and for the DM densities estimated around the two heaviest known pulsars it is only $\sim10^{-14}$--$10^{-13}\,M_\odot$ \citep{Ivanytskyi_2020}. Substantial dark cores therefore require mechanisms beyond gravitational accretion \citep{Ellis_2018}.

A second reason is structural, and it is particularly stringent for WDs. For $m_\chi=1\,\mathrm{GeV}/c^2$, dark cores of $\sim0.1\,M_\odot$ can reduce the stellar radius by about a factor of two and lower the Chandrasekhar mass by up to $40\%$ \citep{Leung_2013}. In general-relativistic two-fluid models with $0.1$--$10\,\mathrm{GeV}$ fermions, DM-admixed WDs of $\approx1.3\,M_\odot$ can have radii of only $\sim500\,\mathrm{km}$ \citep{Carvalho_2025}. Measured WD masses and radii, by contrast, agree with the mass--radius relation of ordinary degenerate stars, both in parallax-based samples \citep{Tremblay_2017,Bedard_2017} and in model-independent determinations from eclipsing binaries \citep{Parsons_2017}. Observational analyses of DM-admixed NSs likewise favor percent-level or smaller fractions. For fermionic DM interacting only through gravity, the observed NS maximum mass limits the DM fraction to below $2\%$, and the simultaneous mass--radius measurement of PSR~J0740$+$6620 could reduce this bound to $0.3\%$ \citep{Zhang_2025}. A two-fluid Bayesian analysis including NICER mass--radius data found median fractions of $2.28\%$ and $2.81\%$ for two hadronic EoSs, despite a uniform prior extending to $20\%$ \citep{Arvikar_2025}. Our $95\%$ upper limits, from $1.88\%$ for G4348 to $7.92\%$ for G1752, fit this picture: the data disfavor admixtures large enough to displace the stars from their measured masses and surface gravities, while still allowing the percent-level fractions that formation in DM-rich environments could produce. As for the NS bounds, these limits depend on the adopted DM microphysics and stellar EoS.

The joint contours in Fig.~\ref{fig:corners} also show that the constraints on the two parameters are correlated. Larger allowed DM fractions are associated with larger values of $x_0$, and hence with a higher central density of ordinary matter. The dark component changes the gravitational field acting on the stellar fluid, while the adjustment of $x_0$ changes its central pressure and density. Along the elongated posterior region, these changes allow different internal compositions to reproduce similar masses and surface gravities. This provides a physical explanation for why small admixtures can remain compatible with the data even when an ordinary WD already gives a satisfactory fit. The correlation does not extend with equal probability to arbitrary fractions: the posterior density falls rapidly as $f_{\rm DM}$ increases, and the joint contours remain connected to the no-DM boundary.

The contrast between G4348 and the broader distributions of the other objects in Fig.~\ref{fig:fdm_posteriors}, illustrated for G1752 in Fig.~\ref{fig:corners}(b), therefore reflects both measurement precision and the response of the stellar model to $(x_0,f_{\rm DM})$. Smaller uncertainties need not produce a peak at a nonzero fraction. When the measurements are already well described close to the ordinary-WD limit, greater precision can instead concentrate the posterior in that region and tighten the upper bound. For G4348, the corner plot shows precisely this concentration toward small fractions, together with a well-defined range of central ordinary-matter densities.

\subsection{Physical origin of the limits}\label{sec:V_origin}

\begin{figure*}[t]
    \centering
    \includegraphics[width=\textwidth]{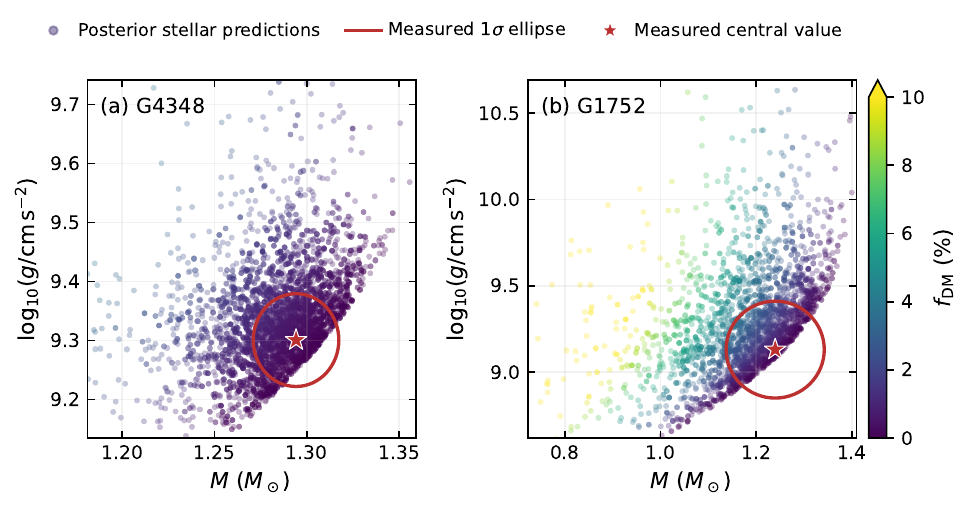}
    \caption{Mass and surface-gravity predictions calculated from the posterior samples of (a) G4348 and (b) G1752 ($5000$ and $3000$ draws, respectively), colored by $f_{\rm DM}$. The axis ranges differ between the panels, reflecting the different observational uncertainties of the two objects, which are listed in Table~\ref{tab:observed_sample}. The star marks the measured central values, and the ellipse, with semiaxes equal to the quoted uncertainties, corresponds to $r_M^2+r_{\log g}^2=1$, with the residuals defined in Sec.~\ref{sec:IV}; it indicates the observational error scale and is not a joint $68\%$ credible contour. The color scale is shared by both panels and saturates at $10\%$; credible upper bounds follow from the posterior probabilities in Fig.~\ref{fig:fdm_posteriors}.}
    \label{fig:Mlogg}
\end{figure*}

The corresponding stellar configurations are displayed in Fig.~\ref{fig:Mlogg} for G4348 and G1752, the two objects compared in Fig.~\ref{fig:corners}, where each posterior parameter pair is mapped into the $(M,\log g)$ plane. For G4348, the measured central values lie within a dense region of predictions with low DM fractions. Configurations with larger fractions extend preferentially toward lower masses, becoming less populated as they depart from the observed region. G1752 shows the same behavior, and its measured central values also lie close to the low-DM edge of the predictions. The two objects differ in the DM fractions involved: at the same distance from the measured values, expressed in units of the uncertainties of each object, the configurations of G4348 carry fractions about three times smaller than those of G1752. The more precise measurements of G4348 thus reach the same level of tension with a smaller dark component, consistent with its upper limit being the tightest in the sample.
Mapping the posterior samples of the other four objects in the same way gives the same picture for the whole sample: the measured mass lies on the high-mass side of the predictions, where the DM fraction is smallest, while configurations with larger fractions are systematically lighter. As expected for GeV-scale particles, an admixed DM component lowers the maximum mass of WDs \citep{Sandin_2009,Leung_2013,Carvalho_2025,Sahoo_2026} and neutron stars \citep{Li_2012,Xiang_2014,Ellis_2018,Ivanytskyi_2020}, whereas sub-GeV particles can raise it \citep{Chan_2022}. The correlated increase of $x_0$ offsets this reduction only in part, so that configurations with larger DM fractions move away from the measured mass and receive less posterior probability.
The same observations thus allow a range of compositions, while assigning most of the posterior probability to configurations with a small dark component.

The asymmetry of these distributions follows from the mapping between the inferred parameters and the observables, together with the restriction $f_{\rm DM}\geq0$. There is no requirement that the predictions fill the observational ellipse symmetrically. In both panels, the larger-fraction configurations occupy the side of the distribution that moves away from the low-DM boundary, illustrating how the stellar response restricts the allowed admixture. Since these are the same mass and surface-gravity measurements used in the inference, the plots explain the origin of the posterior constraints rather than providing an independent observational test.

\begin{figure*}[t]
    \centering
    \includegraphics[width=\textwidth]{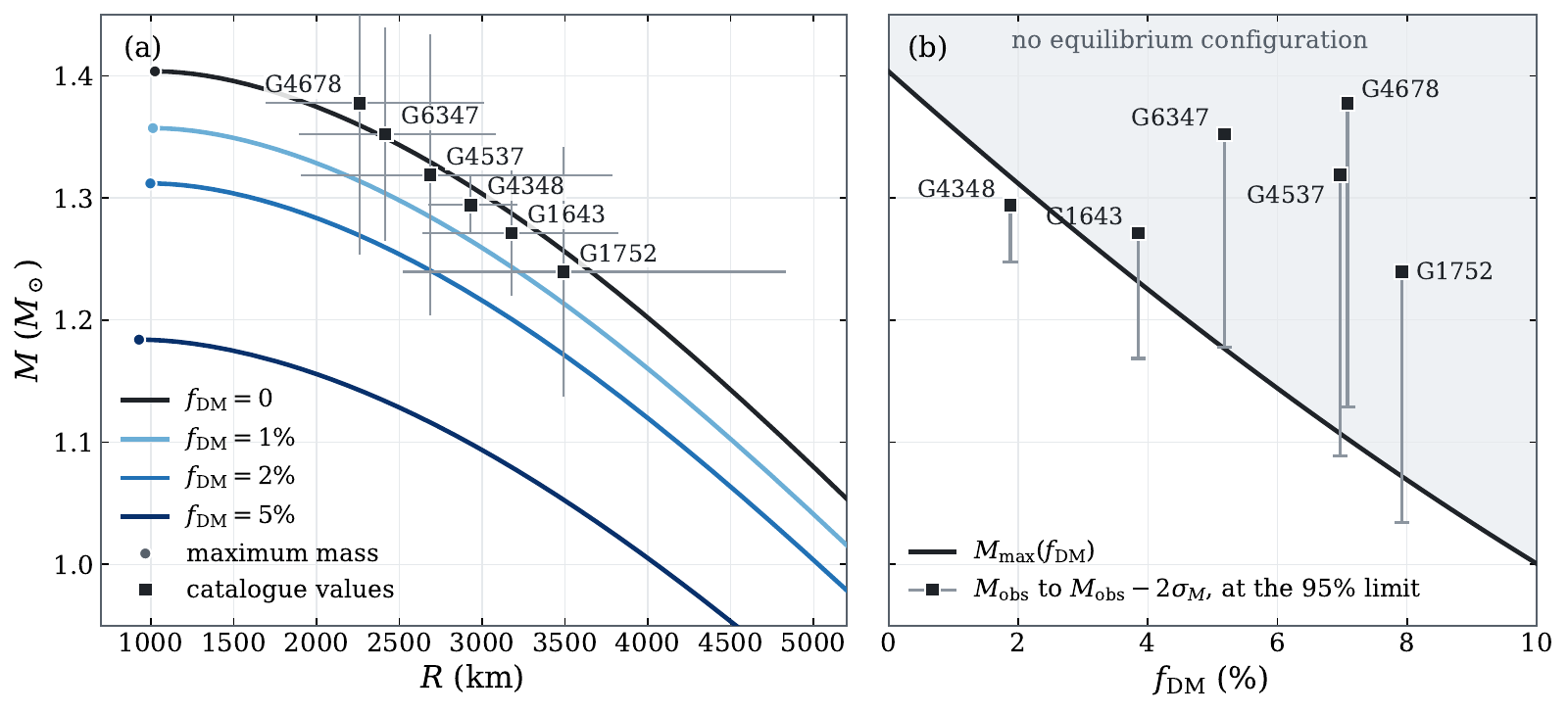}
    \caption{(a) Mass--radius sequences of the two-fluid model for $m_\chi=1\,\mathrm{GeV}/c^2$, $y=0$, and $f_{\rm DM}=0$, $1\%$, $2\%$, and $5\%$, drawn up to their maximum mass (circles). Squares mark the six WDs, with $M$ from \citet{Fusillo_2021} and $R=(GM/g)^{1/2}$ obtained from the catalogue mass and surface gravity; the radius error bars propagate $\sigma_M$ and $\sigma_{\log g}$ as independent errors. Because both quantities come from the same photometric fit, the points indicate the location of the stars rather than independent radius measurements. (b) Maximum mass as a function of $f_{\rm DM}$; no equilibrium configuration exists in the shaded region. For each star, the square marks $M_{\rm obs}$ at its $95\%$ upper limit on $f_{\rm DM}$, and the bar extends down to $M_{\rm obs}-2\sigma_M$.}
    \label{fig:mass_radius}
\end{figure*}

Figure~\ref{fig:mass_radius}(a) shows the six objects in the mass--radius plane, together with equilibrium sequences of the two-fluid model for increasing DM fractions. The dark component makes the configurations more compact and lowers the maximum mass of the sequence, in agreement with previous studies of DM-admixed WDs \citep{Leung_2013,Carvalho_2025,Sahoo_2026}. A similar reduction of the critical mass of degenerate stellar cores was found for mirror DM, where a few percent of mirror baryons lowers it by $\sim0.1\,M_\odot$ \citep{Sandin_2009}. In our model, the maximum mass decreases from $1.404\,M_\odot$ without DM to $1.357$, $1.312$, and $1.184\,M_\odot$ for $f_{\rm DM}=1\%$, $2\%$, and $5\%$, that is, by about $0.044\,M_\odot$ per percent of DM. Since no configuration with a given $f_{\rm DM}$ can exceed this maximum, whatever its central density, the reduction is most restrictive for stars near the top of the sequence, as is the case for our sample, with $1.24\leq M_{\rm obs}/M_\odot\leq1.38$.

The maximum mass of our sequence without DM, $1.404\,M_\odot$, is slightly higher than the mass above which general-relativistic CO-core WDs become unstable, $1.382\,M_\odot$ \citep{Althaus_2023}. The difference arises because our model treats the ordinary matter as an ideal, zero-temperature electron gas with $\mu_e=2$. It therefore neglects two effects that lower the maximum mass of real CO WDs. The first is the Coulomb interaction between electrons and nuclei, which reduces the pressure \citep{Hamada_1961,Rotondo_2011}. The second is electron capture by nuclei (inverse $\beta$ decay) \citep{Chamel_2015}, which for oxygen begins at $\approx1.9\times10^{10}\,\mathrm{g\,cm^{-3}}$ \citep{Rotondo_2011,Althaus_2023}, slightly below the central density of our maximum-mass configuration, $\approx2.3\times10^{10}\,\mathrm{g\,cm^{-3}}$. With both effects included, general-relativistic calculations give $1.386\,M_\odot$ for pure-carbon and $1.380\,M_\odot$ for pure-oxygen WDs \citep{Rotondo_2011}, in agreement with \citet{Althaus_2023}. The resulting offset, $\approx0.02\,M_\odot$, is comparable to the smallest mass uncertainty in our sample, $\sigma_M=0.023\,M_\odot$ for G4348. Quantifying how these corrections would change the upper limits on $f_{\rm DM}$ would require recomputing the two-fluid sequences with a more complete equation of state for ordinary matter and repeating the inference.

Figure~\ref{fig:mass_radius}(b) illustrates how the decrease of the maximum mass with $f_{\rm DM}$ translates into the upper limits. The underlying argument is familiar from neutron stars, where the requirement that the maximum mass exceed the masses of the heaviest observed pulsars has been used to constrain DM admixtures \citep{Li_2012,Ellis_2018,Ivanytskyi_2020,Shakeri_2024,Zhang_2025}. In our analysis, this requirement is not imposed explicitly. It follows from the stellar model itself, which cannot produce configurations heavier than $M_{\max}(f_{\rm DM})$ for any value of $x_0$. Because the measured masses carry sizable uncertainties, the exclusion is gradual rather than sharp: a configuration slightly lighter than the measured mass remains acceptable, whereas one that falls short by several $\sigma_M$ does not. To illustrate this, each bar in Fig.~\ref{fig:mass_radius}(b) is placed at the $95\%$ upper limit of a star and extends from $M_{\rm obs}$ down to $M_{\rm obs}-2\sigma_M$. For G1752, G4537, G4678, and G6347, which have the largest mass uncertainties, the lower end of the bar lies close to the $M_{\max}(f_{\rm DM})$ curve. In other words, for these objects the upper limit falls approximately where the heaviest configuration allowed by the DM fraction is two standard deviations lighter than the measured mass. This comparison only illustrates the mechanism; it is not how the limits are computed. It uses only the mass and a fixed threshold of $2\sigma_M$. The upper limits in Table~\ref{tab:model_probabilities}, in contrast, follow from the full joint posterior. The Student-$t$ likelihood of Sec.~\ref{sec:IV} penalizes a configuration progressively as its predicted mass and surface gravity move away from the measurements; for each $f_{\rm DM}$, this likelihood is averaged over $x_0$, weighted by its prior; and the $95\%$ limit is the value of $f_{\rm DM}$ below which lies $95\%$ of its marginal posterior probability. The two approaches agree for the four stars with the largest mass uncertainties, but not for the two with the smallest ones, as discussed next.

For G1643 and G4348, which have the smallest uncertainties, the limits are tighter than this argument alone would suggest: $3.86\%$ and $1.88\%$, instead of about $5.4\%$ and $3.5\%$. For these objects, the surface gravity also contributes. At fixed mass, the dark component makes the star smaller and therefore raises $\log g$, as seen in Fig.~\ref{fig:mass_radius}(a). Radius measurements play a similar role for neutron stars, where they tighten the bounds obtained from the maximum mass alone \citep{Shakeri_2024,Zhang_2025}. Overall, the bounds on $f_{\rm DM}$ can be understood largely as a consequence of the reduction of the maximum mass, sharpened by $\log g$ when it is precisely measured. This makes ultramassive WDs particularly suitable for this test. Stars lighter than about $1.0\,M_\odot$, in contrast, remain below $M_{\max}$ even for $f_{\rm DM}=10\%$ [Fig.~\ref{fig:mass_radius}(b)]. For them, a bound would have to rely on the smaller radius and higher surface gravity of admixed configurations at fixed mass \citep{Leung_2013,Sahoo_2026,Carvalho_2026}, or on other observables, such as radial oscillation frequencies \citep{Carvalho_2025} and tidal deformabilities \citep{Chan_2022,Carvalho_2026}.

Although the inferred fractions are small compared with the total stellar mass, for the masses in our sample fractions of a few percent still correspond to dark components of order $10^{-2}$--$10^{-1}\,M_\odot$, comparable to the dark cores whose structural effects were discussed above. Both fluids contribute to the gravitational field, but the pressure of each component supports only that component; a centrally concentrated dark fluid can therefore modify the ordinary-matter distribution even when it contributes a small fraction of the total mass. The present bounds constrain this structural freedom.

All results above refer to $m_\chi=1\,\mathrm{GeV}/c^2$ without self-interaction, and they cannot be extrapolated directly to other particle masses. For a free Fermi gas, the maximum mass of a self-gravitating configuration scales as $m_\chi^{-2}$, being $\approx0.63\,M_\odot$ for $m_\chi=1\,\mathrm{GeV}/c^2$, and its radius decreases in the same way \citep{Narain_2006}. Heavier particles therefore form lighter and more compact cores. For $m_\chi=10$ and $100\,\mathrm{GeV}/c^2$, stable DM-admixed WDs exist only for dark cores below $\mathcal{O}(10^{-3})$ and $\mathcal{O}(10^{-6})\,M_\odot$, respectively, and their global properties, including the maximum mass, are essentially those of WDs without DM \citep{Leung_2013}. Dark components of $10^{-2}$--$10^{-1}\,M_\odot$, as considered here, cannot then exist in equilibrium, and the admissible ones leave the mass and surface gravity essentially unchanged. Lighter particles behave differently. For $m_\chi=0.1\,\mathrm{GeV}/c^2$, the dark component is more extended \citep{Chan_2022}, and its effect on the structure is negligible near the maximum mass but dominant at low central densities \citep{Carvalho_2025}. Because our bounds arise mainly from the reduction of the maximum mass, we expect them to be weaker for such particles, which can even raise the maximum mass \citep{Chan_2022}. Self-interactions would also change the picture: for a sufficiently strong repulsive interaction, the maximum mass of a fermion star and its radius both increase linearly with the interaction strength \citep{Narain_2006}. Our limits therefore characterize the GeV regime, in which the dark core is massive and compact enough to lower the maximum mass of ultramassive WDs, rather than fermionic DM in general.

\subsection{Central density and stability}\label{sec:V_density}

\begin{figure}[t]
    \centering
    \includegraphics[width=\linewidth]{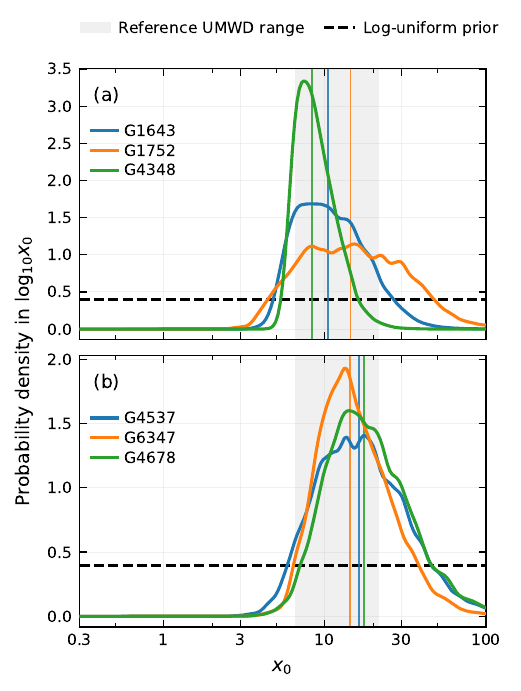}
    \caption{Posterior densities in $\log_{10}x_0$ for the six WDs. The dashed line represents the log-uniform prior over $0.3\leq x_0\leq100$, expressed as a constant density in $\log_{10}x_0$. Colored vertical lines mark the posterior medians. The shaded band, $6.5\lesssim x_0\lesssim21.8$, corresponds to the central-density range of the relativistic CO-core ultramassive-white-dwarf sequences of \citet{Althaus_2023}. It is a reference interval for the physical interpretation of the results and was not imposed during the inference.}
    \label{fig:x0_prior_posterior}
\end{figure}

The inferred values of $x_0$ provide a complementary consistency check on the interiors selected by the observations. Relativistic calculations of ultramassive WDs predict central densities characteristic of strongly degenerate matter \citep{Althaus_2022,Althaus_2023}. In particular, the general-relativistic CO-core sequences of \citet{Althaus_2023}, evaluated at $T_{\rm eff}=10^4\,\mathrm{K}$, span ordinary-matter central densities from approximately $5.34\times10^8\,\mathrm{g\,cm^{-3}}$ for a $1.29\,M_\odot$ configuration to $2.03\times10^{10}\,\mathrm{g\,cm^{-3}}$ for a $1.382\,M_\odot$ configuration. Through Eq.~\eqref{eq:rho_x0}, this interval corresponds approximately to
\begin{equation}
6.5\lesssim x_0\lesssim21.8,
\label{eq:x0_reference_range}
\end{equation}
represented by the shaded band in Fig.~\ref{fig:x0_prior_posterior}.

The posterior peaks and median indicators for all six objects lie within this reference interval. G4348 has the most concentrated distribution, while the other objects retain broader tails toward larger $x_0$. Its central $68\%$ interval, $6.63\leq x_0\leq11.68$, is entirely contained in the shaded band, and its median corresponds to $\rho_c\simeq1.1\times10^9\,\mathrm{g\,cm^{-3}}$. The broader distributions show that the observations do not determine every interior with the same precision, but the preferred density scale is consistent across the sample with that of ultramassive WDs.

This agreement is particularly useful because the expected density range was not imposed through a narrow prior. We allowed $0.3\leq x_0\leq100$, corresponding to approximately $5.3\times10^4\lesssim\rho_c\lesssim2.0\times10^{12}\,\mathrm{g\,cm^{-3}}$, or about $7.6$ orders of magnitude in central density. For the adopted logarithmic weighting, the reference band contains only
\begin{equation}
P_{\rm prior}(6.5<x_0<21.8)
=\frac{\ln(21.8/6.5)}{\ln(100/0.3)}\simeq0.21
\label{eq:x0_prior_band}
\end{equation}
of the prior probability. Nearly four fifths of that probability is therefore assigned to values outside the band. Nevertheless, after the mass and surface-gravity constraints are included, the posterior peaks fall inside it. The inference recovers the central-density regime associated with ultramassive WDs despite having enough prior freedom to explore substantially different interiors.

The reference band comes from stellar evolutionary calculations relevant to the interpretation of observed ultramassive WDs; it is not a direct measurement of their central density. Moreover, adding DM changes the relation between total stellar mass and ordinary-matter central density. Agreement with this interval should therefore be understood as consistency of the inferred density scale, without requiring a one-to-one correspondence with an ordinary-WD evolutionary sequence. In particular, the correlated increase of $x_0$ with $f_{\rm DM}$ can accommodate small admixtures while retaining a preferred ordinary-matter density characteristic of this class of stars. 

The prior on $x_0$ imposes no stability condition (Sec.~\ref{sec:IV}), so that the data alone determine how much posterior probability falls on stable configurations. For a single-fluid star, the maximum mass marks the onset of radial instability, with configurations of $dM/d\rho_c<0$ unstable. \citet{Carvalho_2025} found that the frequency of the fundamental radial mode of DM-admixed WDs approaches zero near the maximum mass and concluded that this criterion can also be applied to their equilibrium sequences. We therefore use the maximum mass of each sequence of fixed $f_{\rm DM}$ as an approximate stability boundary. This point moves from $x_0\simeq22.8$ without DM to $x_0\simeq52$ for $f_{\rm DM}=5\%$, and lies beyond the prior bound $x_0=100$ for $f_{\rm DM}\gtrsim10.5\%$. The posterior peaks and medians of $x_0$, which lie within the reference band of Eq.~\eqref{eq:x0_reference_range}, are therefore on the stable branch even without DM. Beyond the boundary lies less than $0.3\%$ of the posterior probability for G4348 and G1643, and between $1.1\%$ and $3.3\%$ for the other four objects, which have the largest uncertainties. These configurations reproduce the measured mass but predict a surface gravity typically more than three standard deviations above the measured value. They retain posterior probability because of the heavier tails of the Student-$t$ likelihood: with a Gaussian likelihood, obtained by the re-weighting described below, their share falls below $0.4\%$ for all objects. Excluding them changes the upper limits on $f_{\rm DM}$ by at most $0.07$ percentage points. When the priors of both models are restricted to the stable branch, $\ln B_{\rm DM,0}$ decreases by $0.25$--$0.27$ for all six objects. This shift is a prior-volume effect of the kind discussed below: the restriction removes about a quarter of the prior probability of $\mathcal{M}_0$, whose maximum-mass point lies at $x_0\simeq22.8$, but only $4\%$ of that of $\mathcal{M}_{\rm DM}$, so the ordinary-WD model becomes slightly more favored.

\subsection{Bayesian evidence and the Occam penalty}\label{sec:V_comparison}

\begin{figure*}[t]
    \centering
    \includegraphics[width=0.90\textwidth]{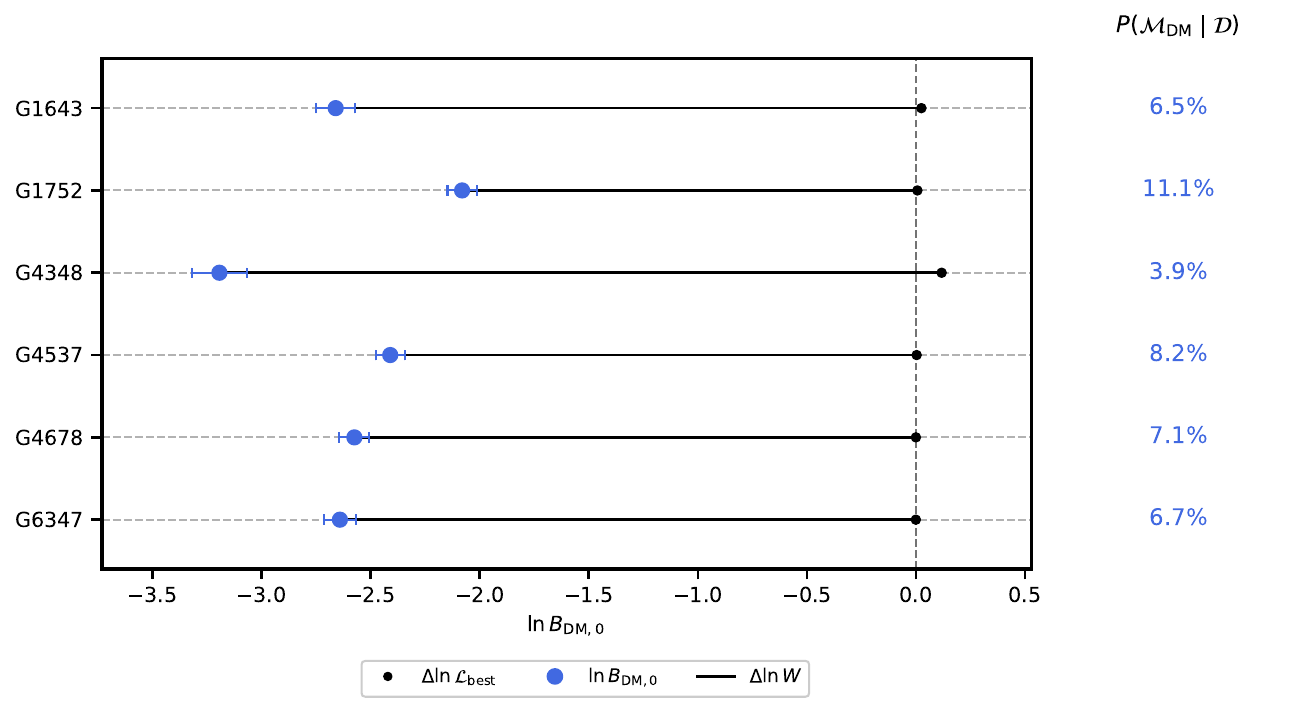}
    \caption{Best-fit and Occam contributions to the model comparison for the six WDs. Black points show $\Delta\ln\mathcal{L}_{\rm best}$, defined as the best sampled log-likelihood of the DM model minus that of the ordinary-WD model. Blue points show $\ln B_{\rm DM,0}$ with their reported numerical uncertainties. Connecting segments represent the signed contribution $\Delta\ln W$ in Eq.~\eqref{eq:occam_decomposition}. The dashed vertical line marks equal evidences; the right-hand column gives the posterior DM-model probabilities for equal prior model probabilities.}
    \label{fig:bayes_occam}
\end{figure*}

We now return to the model comparison. Figure~\ref{fig:bayes_occam} shows that including DM leaves the quality of the best fit essentially unchanged for all six objects. The differences between the best sampled log-likelihoods remain close to zero; even the largest visible gain, for G4348, is only of order $0.1$ in log-likelihood. Since the ordinary-WD model is recovered as $f_{\rm DM}\to0$, its successful description of the observations remains available in the extended model. The result of exploring nonzero fractions is that no substantially better agreement is found. The corner plot helps explain how the admixed configurations retain that agreement: variations in the dark component are accompanied by adjustments in $x_0$ along the correlated region, allowing different interiors to reproduce similar masses and surface gravities.

The evidence accounts for more than this best agreement, since it averages the likelihood over the normalized prior. A model can reach a high likelihood in a small region of its parameter space while assigning much of its prior probability to configurations that describe the measurements less well. To express the relative contributions, we write
\begin{equation}
\begin{split}
\ln B_{\rm DM,0}
&=\Delta\ln\mathcal{L}_{\rm best}+\Delta\ln W,\\
W_i&=\frac{\mathcal{Z}_i}{\mathcal{L}_{{\rm best},i}},
\end{split}
\label{eq:occam_decomposition}
\end{equation}
where each difference is the DM-model value minus the ordinary-WD-model value, and $\mathcal{L}_{{\rm best},i}$ is the largest likelihood sampled for model $i$. The effective Occam factor $W_i$ measures the prior-averaged likelihood relative to that best sampled value. For the nonuniform prior used here, it describes a probability-weighted contribution rather than an unweighted geometric volume.

Figure~\ref{fig:bayes_occam} shows that the negative contribution from $\Delta\ln W$ dominates the comparison, with $\ln B_{\rm DM,0}$ ranging approximately from $-3.2$ to $-2.1$. Both models can reproduce the measurements with nearly equal best-fit quality, but only a limited part of the additional parameter space retains that agreement as the dark fraction increases. The evidence consequently favors the ordinary-WD model. G4348 illustrates this behavior particularly clearly: the small gain in its best sampled likelihood is accompanied by $\ln B_{\rm DM,0}\simeq-3.2$ and the lowest posterior DM-model probability in the sample. Its precise observations restrict the allowed admixture to a narrow region, consistently with the $1.88\%$ upper limit, while leaving little room for improvement over the ordinary-WD fit.

The role of the prior follows from this averaging. Extending the allowed range into regions with low likelihood can lower the evidence even while leaving the best fit available. Likewise, changing the prior weighting can change the evidence without changing the location or value of a likelihood maximum that remains inside the allowed bounds. The preference found here therefore applies to the adopted priors; the figure does not by itself quantify how the model probabilities would respond to different bounds. What it does establish is that the preference is driven mainly by the Occam contribution, while the inclusion of DM has little effect on the best-fit quality.

For the bound on $f_{\rm DM}$, this dependence can be made explicit. Because $\mathcal{M}_0$ is the $f_{\rm DM}=0$ limit of $\mathcal{M}_{\rm DM}$, and both models adopt the same prior on $x_0$, independent of $f_{\rm DM}$, the Bayes factor reduces to the Savage--Dickey density ratio \citep{Dickey_1971,Trotta_2007},
\begin{equation}
B_{\rm DM,0}=\frac{\pi(f_{\rm DM}=0\mid\mathcal{M}_{\rm DM})}{p(f_{\rm DM}=0\mid\mathcal{D},\mathcal{M}_{\rm DM})},
\label{eq:savage_dickey}
\end{equation}
that is, the ratio between the prior and the marginal posterior densities of $f_{\rm DM}$ at the no-DM boundary. For the uniform prior of Eq.~\eqref{eq:prior_f}, the numerator equals $1/f_{\max}$. The observations raise the posterior density at $f_{\rm DM}=0$ to between about $9$ and $25$ times this prior value, and Eq.~\eqref{eq:savage_dickey}, evaluated from the posterior samples, reproduces the nested-sampling values of $\ln B_{\rm DM,0}$ to within $0.1$ for all six objects. The Occam penalty therefore measures how strongly the observations narrow the range of $f_{\rm DM}$ relative to the prior, which is why the most precise object, G4348, receives the largest penalty. The same relation fixes the dependence on the prior bound: provided the posterior remains well inside the prior range, replacing $f_{\max}$ by $f_{\max}'$ shifts $\ln B_{\rm DM,0}$ by approximately $\ln(f_{\max}/f_{\max}')$, while leaving the best fit unchanged.

We tested this dependence directly with a second set of runs that differ from the main analysis only in the prior bound, $f_{\max}=0.15$. Halving the prior range raises $\ln B_{\rm DM,0}$ by $0.60$--$0.72$, consistent with the expected $\ln2\simeq0.69$ within the numerical uncertainties, and increases $P(\mathcal{M}_{\rm DM}\mid\mathcal{D})$ from $3.9$--$11.1\%$ to $7.1$--$20.2\%$. The ordinary-WD model therefore remains preferred for all six objects, although less strongly. The $95\%$ upper limits, in contrast, remain essentially unchanged: they differ from the values in Table~\ref{tab:model_probabilities} by at most $0.6$ percentage points, or $8\%$ of their values, and now range from $1.91\%$ for G4348 to $7.29\%$ for G1752. The small, mostly negative differences are consistent with the narrower prior removing the far tails of the broadest posteriors, which extend beyond $f_{\rm DM}=15\%$. The model probabilities thus depend on how much parameter space is assigned to the admixed model, whereas the upper limits are set by the data.

The choice of likelihood acts differently. Repeating the analysis with a Gaussian likelihood, by re-weighting the posterior samples with the ratio of the two likelihoods \citep{Gelman_2013}, gives tighter upper limits, between $1.57\%$ for G4348 and $6.06\%$ for G1752, that is, $17$--$29\%$ below the Student-$t$ values. In contrast, $\ln B_{\rm DM,0}$ obtained from Eq.~\eqref{eq:savage_dickey} decreases by only $0.05$--$0.10$. The heavier tails of the Student-$t$ likelihood mainly widen the tail of the $f_{\rm DM}$ posterior, which sets the upper limits, while the posterior density at $f_{\rm DM}=0$, which sets the Bayes factor, is almost unchanged. The Student-$t$ upper limits are therefore conservative, and the preference for $\mathcal{M}_0$ is insensitive to the choice between these two likelihoods.

A Bayesian model comparison for DM in WDs has also been carried out by \citet{CasteloMourelle_2026}, with the opposite outcome. They modeled the dark component as an ultralight bosonic scalar field coupled to a polytropic WD and analyzed WDs whose masses have been measured both from the gravitational redshift and with electromagnetic methods, the most massive being Sirius~B, at $\approx1.1\,M_\odot$. The redshift masses exceed the electromagnetic ones by up to $\sim10\%$. The scalar field can account for this difference, since it adds gravitational mass without contributing to the electromagnetic determination, and the required fractions are $\sim5$--$15\%$. Their scalar-field model is favored over a model with equal masses by an evidence ratio of $\simeq56$, for boson masses of $\sim10^{-11}$--$10^{-9}$~eV \citep{CasteloMourelle_2026}. The difference from our result lies mainly in the data. Their observables contain a discrepancy that the dark component can absorb, and the improvement of the fit outweighs the Occam penalty. Our masses and surface gravities, in contrast, come from a single photometric fit through the mass--radius relation of ordinary WDs (Sec.~\ref{sec:IV}) and carry no comparable discrepancy, so including DM does not improve the best fit (Fig.~\ref{fig:bayes_occam}) and only the Occam penalty remains. The two results are therefore not in conflict, even though their fractions exceed most of our upper limits: they concern different DM candidates, a scalar field that forms either a compact core or a configuration extending over the whole star versus a compact core of GeV fermions, and stars of different masses. Their analysis also illustrates the value of a mass obtained from the gravitational redshift, which does not rely on a mass--radius relation \citep{CasteloMourelle_2026}; for FBWDs, such a measurement would provide an additional test for a dark component.

For the present sample, mass and surface gravity constrain the amount of DM that may be present more effectively than they distinguish a small admixture from an ordinary WD. The two-fluid description retains configurations with nearly the same observational agreement and a central ordinary-matter density consistent with the ultramassive-WD regime. Within the adopted particle model, these results place upper bounds on an additional gravitating component without establishing a need for it in the observed stars. Further discrimination would benefit from independent mass determinations or observables sensitive to the stellar interior, which could constrain the correlated configurations left unresolved by the current data.

\section{Conclusions}\label{sec:VI}

In this work, we have investigated the structural compatibility of FBWDs with an admixed component of non-interacting fermionic DM ($m_\chi = 1~\text{GeV}/c^2$). Modeling the stars as two general-relativistic fluids coupled solely through gravity, we evaluated the observed masses and surface gravities of six FBWDs from the catalogue of \citet{Fusillo_2021} with dynamic nested sampling. A Student-$t$ likelihood ($\nu=4$) was adopted to accommodate potential unaccounted systematic uncertainties in the atmospheric fits.

The Bayesian model comparison consistently favors the standard baryonic WD scenario ($\mathcal{M}_0$) over the DM-admixed model ($\mathcal{M}_{\rm DM}$) across all analyzed objects. The resulting Bayes factors range from $\ln B_{\text{DM},0} = -3.19 \pm 0.13$ for G4348 to $-2.08 \pm 0.07$ for G1752, yielding posterior probabilities $P(\mathcal{M}_{\rm DM}\mid\mathcal{D})$ between $3.9\%$ and $11.1\%$ under equal model priors. Decomposing the Bayes factor shows that this preference is driven entirely by the Occam penalty ($\Delta \ln W$), as the DM model achieves virtually identical best-fit likelihoods compared to the null model ($\Delta \ln \mathcal{L}_{\text{best}} \approx 0$). The preference therefore reflects the prior volume assigned to $f_{\rm DM}$ rather than a worse fit: halving the prior range raises $\ln B_{\rm DM,0}$ by $0.60$--$0.72$, close to the expected $\ln 2$.

From the joint parameter inference, we derived $95\%$ credible upper limits on the DM mass fraction ($f_{\text{DM}}^{95\%}$), ranging from $1.88\%$ for G4348 to $7.92\%$ for G1752. These are separate bounds for each star, not a fraction typical of the FBWD population. Mechanistically, these bounds stem largely from the systematic reduction of the maximum sustainable stellar mass, which decreases by approximately $0.044\,M_\odot$ per $1\%$ of added DM. For targets near the top of the mass sequence ($1.24 \le M_{\text{obs}}/M_\odot \le 1.38$), configurations with larger dark fractions reduce $M_{\text{max}}$ below the observed values and are progressively disfavored by the posterior. For G1643 and G4348, which have the smallest uncertainties, the surface gravity tightens the limits further. The bounds are robust to the prior range, changing by at most $0.6$ percentage points when $f_{\max}$ is halved, whereas a Gaussian likelihood would make them $17$--$29\%$ tighter, so the Student-$t$ values are the conservative ones. Furthermore, the posterior medians of the central Fermi momentum parameter $x_0$ lie within the reference band $6.5 \lesssim x_0 \lesssim 21.8$, so the inferred central baryonic densities ($\rho_c \sim 10^9\text{--}10^{10}~\text{g cm}^{-3}$) are consistent with general-relativistic carbon--oxygen ultramassive WD models.

These conclusions rest on simplifying assumptions. We considered a single particle mass, $m_\chi=1\,\mathrm{GeV}/c^2$, without self-interaction, and the limits depend on the adopted DM microphysics. The ordinary matter was described as an ideal, zero-temperature electron gas, which overestimates the maximum mass of CO WDs by $\approx0.02\,M_\odot$ (Sec.~\ref{sec:V_origin}). The catalogue masses are derived from the fitted surface gravities and effective temperatures through a mass--radius relation computed for WDs without DM, and their uncertainties were treated as independent (Sec.~\ref{sec:IV}). Dynamical stability was assessed only through the maximum-mass criterion; the configurations beyond the maximum mass carry at most $3.3\%$ of the posterior probability and leave the upper limits essentially unchanged (Sec.~\ref{sec:V_density}). Finally, we did not address how a WD could acquire a dark component, since capture after the formation of the star cannot build the dark cores considered here (Secs.~\ref{sec:III} and~\ref{sec:V_limits}).

In summary, current atmospheric determinations of mass and surface gravity effectively bound the maximum allowable hidden mass within FBWDs, yet remain insufficient to distinguish a small dark component from pure baryonic configurations. Disentangling the correlated internal parameters will require direct radius determinations, such as those from eclipsing binaries \citep{Parsons_2017}, or interior-sensitive observables, such as radial oscillation frequencies \citep{Carvalho_2025} and tidal deformabilities \citep{Chan_2022,Carvalho_2026}.

\begin{acknowledgments}
E.H.R. acknowledges support from grant \#2025/15506-4, S\~ao Paulo Research Foundation (FAPESP).
I.A.L. is grateful for the support provided by Funda\c{c}\~ao de Amparo \`a Pesquisa e Inova\c{c}\~ao do Esp\'irito Santo (FAPES, grant No.~2025-0XDTW).
E.O. acknowledges financial support from the Funda\c{c}\~ao Cearense de Apoio ao Desenvolvimento Cient\'ifico e Tecnol\'ogico (FUNCAP) through the BPI program under Grant No.~BP6-0241-00335.01.00/25.
J.G.C. is grateful for the support of FAPES (1020/2022, 1081/2022, 976/2022, 332/2023), CNPq (306018/2025-0), and FAPESP (grant No. 2021/01089-1). This work was also supported by the Universidade Federal do Espírito Santo (UFES).
The authors acknowledge the use of computational resources from the \href{https://computacaocientifica.ufes.br/scicom}{Sci-Com Lab} of the Department of Physics at UFES, supported by FAPES, CAPES, and CNPq.
\end{acknowledgments}

\vspace{1.5\baselineskip}
\section*{Data availability}
The observational data analyzed in this article are openly available in the catalogue of \citet{Fusillo_2021}, and the values used are listed in Table~\ref{tab:observed_sample}. The posterior samples and the stellar models computed in this work are not publicly available, because their release is governed by the data management plan of the project funded by the S\~ao Paulo Research Foundation (FAPESP). Within the terms of that plan, they are available from the authors upon reasonable request.

\bibliography{apssamp}

\begin{thebibliography}{68}%
\makeatletter
\providecommand \@ifxundefined [1]{%
 \@ifx{#1\undefined}
}%
\providecommand \@ifnum [1]{%
 \ifnum #1\expandafter \@firstoftwo
 \else \expandafter \@secondoftwo
 \fi
}%
\providecommand \@ifx [1]{%
 \ifx #1\expandafter \@firstoftwo
 \else \expandafter \@secondoftwo
 \fi
}%
\providecommand \natexlab [1]{#1}%
\providecommand \enquote  [1]{``#1''}%
\providecommand \bibnamefont  [1]{#1}%
\providecommand \bibfnamefont [1]{#1}%
\providecommand \citenamefont [1]{#1}%
\providecommand \href@noop [0]{\@secondoftwo}%
\providecommand \href [0]{\begingroup \@sanitize@url \@href}%
\providecommand \@href[1]{\@@startlink{#1}\@@href}%
\providecommand \@@href[1]{\endgroup#1\@@endlink}%
\providecommand \@sanitize@url [0]{\catcode `\\12\catcode `\$12\catcode
  `\&12\catcode `\#12\catcode `\^12\catcode `\_12\catcode `\%12\relax}%
\providecommand \@@startlink[1]{}%
\providecommand \@@endlink[0]{}%
\providecommand \url  [0]{\begingroup\@sanitize@url \@url }%
\providecommand \@url [1]{\endgroup\@href {#1}{\urlprefix }}%
\providecommand \urlprefix  [0]{URL }%
\providecommand \Eprint [0]{\href }%
\providecommand \doibase [0]{https://doi.org/}%
\providecommand \selectlanguage [0]{\@gobble}%
\providecommand \bibinfo  [0]{\@secondoftwo}%
\providecommand \bibfield  [0]{\@secondoftwo}%
\providecommand \translation [1]{[#1]}%
\providecommand \BibitemOpen [0]{}%
\providecommand \bibitemStop [0]{}%
\providecommand \bibitemNoStop [0]{.\EOS\space}%
\providecommand \EOS [0]{\spacefactor3000\relax}%
\providecommand \BibitemShut  [1]{\csname bibitem#1\endcsname}%
\let\auto@bib@innerbib\@empty
\bibitem [{\citenamefont {Fontaine}\ \emph {et~al.}(2001)\citenamefont
  {Fontaine}, \citenamefont {Brassard},\ and\ \citenamefont
  {Bergeron}}]{Fontaine_2001}%
  \BibitemOpen
  \bibfield  {author} {\bibinfo {author} {\bibfnamefont {G.}~\bibnamefont
  {Fontaine}}, \bibinfo {author} {\bibfnamefont {P.}~\bibnamefont {Brassard}},\
  and\ \bibinfo {author} {\bibfnamefont {P.}~\bibnamefont {Bergeron}},\
  }\bibfield  {title} {\bibinfo {title} {The potential of white dwarf
  cosmochronology},\ }\href {https://doi.org/10.1086/319535} {\bibfield
  {journal} {\bibinfo  {journal} {Publications of the Astronomical Society of
  the Pacific}\ }\textbf {\bibinfo {volume} {113}},\ \bibinfo {pages} {409}
  (\bibinfo {year} {2001})}\BibitemShut {NoStop}%
\bibitem [{\citenamefont {Choudhuri}(2010)}]{Choudhuri_2010}%
  \BibitemOpen
  \bibfield  {author} {\bibinfo {author} {\bibfnamefont {A.~R.}\ \bibnamefont
  {Choudhuri}},\ }\href@noop {} {\emph {\bibinfo {title} {Astrophysics for
  Physicists}}}\ (\bibinfo  {publisher} {Cambridge University Press},\ \bibinfo
  {year} {2010})\BibitemShut {NoStop}%
\bibitem [{\citenamefont {{Chandrasekhar}}(1931)}]{Chandrasekhar_1931}%
  \BibitemOpen
  \bibfield  {author} {\bibinfo {author} {\bibfnamefont {S.}~\bibnamefont
  {{Chandrasekhar}}},\ }\bibfield  {title} {\bibinfo {title} {{The Maximum Mass
  of Ideal White Dwarfs}},\ }\href {https://doi.org/10.1086/143324} {\bibfield
  {journal} {\bibinfo  {journal} {Astrophysical Journal}\ }\textbf {\bibinfo
  {volume} {74}},\ \bibinfo {pages} {81} (\bibinfo {year} {1931})}\BibitemShut
  {NoStop}%
\bibitem [{\citenamefont {Kilic}\ \emph {et~al.}(2020)\citenamefont {Kilic},
  \citenamefont {Bergeron}, \citenamefont {Kosakowski}, \citenamefont {Brown},
  \citenamefont {Agüeros},\ and\ \citenamefont {Blouin}}]{Kilic_2020}%
  \BibitemOpen
  \bibfield  {author} {\bibinfo {author} {\bibfnamefont {M.}~\bibnamefont
  {Kilic}}, \bibinfo {author} {\bibfnamefont {P.}~\bibnamefont {Bergeron}},
  \bibinfo {author} {\bibfnamefont {A.}~\bibnamefont {Kosakowski}}, \bibinfo
  {author} {\bibfnamefont {W.~R.}\ \bibnamefont {Brown}}, \bibinfo {author}
  {\bibfnamefont {M.~A.}\ \bibnamefont {Agüeros}},\ and\ \bibinfo {author}
  {\bibfnamefont {S.}~\bibnamefont {Blouin}},\ }\bibfield  {title} {\bibinfo
  {title} {The 100 pc white dwarf sample in the {SDSS} footprint},\ }\href
  {https://doi.org/10.3847/1538-4357/ab9b8d} {\bibfield  {journal} {\bibinfo
  {journal} {The Astrophysical Journal}\ }\textbf {\bibinfo {volume} {898}},\
  \bibinfo {pages} {84} (\bibinfo {year} {2020})}\BibitemShut {NoStop}%
\bibitem [{\citenamefont {Tremblay}\ \emph {et~al.}(2024)\citenamefont
  {Tremblay}, \citenamefont {Bédard}, \citenamefont {O'Brien}, \citenamefont
  {Munday}, \citenamefont {Elms}, \citenamefont {Gentile~Fusillo},\ and\
  \citenamefont {Sahu}}]{Tremblay_2024}%
  \BibitemOpen
  \bibfield  {author} {\bibinfo {author} {\bibfnamefont {P.-E.}\ \bibnamefont
  {Tremblay}}, \bibinfo {author} {\bibfnamefont {A.}~\bibnamefont {Bédard}},
  \bibinfo {author} {\bibfnamefont {M.~W.}\ \bibnamefont {O'Brien}}, \bibinfo
  {author} {\bibfnamefont {J.}~\bibnamefont {Munday}}, \bibinfo {author}
  {\bibfnamefont {A.~K.}\ \bibnamefont {Elms}}, \bibinfo {author}
  {\bibfnamefont {N.~P.}\ \bibnamefont {Gentile~Fusillo}},\ and\ \bibinfo
  {author} {\bibfnamefont {S.}~\bibnamefont {Sahu}},\ }\href
  {https://arxiv.org/abs/2402.14960} {\bibinfo {title} {The {Gaia} white dwarf
  revolution}} (\bibinfo {year} {2024}),\ \Eprint
  {https://arxiv.org/abs/2402.14960} {arXiv:2402.14960 [astro-ph.SR]}
  \BibitemShut {NoStop}%
\bibitem [{\citenamefont {Kepler}\ \emph {et~al.}(2019)\citenamefont {Kepler},
  \citenamefont {Pelisoli}, \citenamefont {Koester}, \citenamefont {Reindl},
  \citenamefont {Geier}, \citenamefont {Romero}, \citenamefont {Ourique},
  \citenamefont {Oliveira},\ and\ \citenamefont {Amaral}}]{Kepler_2019}%
  \BibitemOpen
  \bibfield  {author} {\bibinfo {author} {\bibfnamefont {S.~O.}\ \bibnamefont
  {Kepler}}, \bibinfo {author} {\bibfnamefont {I.}~\bibnamefont {Pelisoli}},
  \bibinfo {author} {\bibfnamefont {D.}~\bibnamefont {Koester}}, \bibinfo
  {author} {\bibfnamefont {N.}~\bibnamefont {Reindl}}, \bibinfo {author}
  {\bibfnamefont {S.}~\bibnamefont {Geier}}, \bibinfo {author} {\bibfnamefont
  {A.~D.}\ \bibnamefont {Romero}}, \bibinfo {author} {\bibfnamefont
  {G.}~\bibnamefont {Ourique}}, \bibinfo {author} {\bibfnamefont {C.~d.~P.}\
  \bibnamefont {Oliveira}},\ and\ \bibinfo {author} {\bibfnamefont {L.~A.}\
  \bibnamefont {Amaral}},\ }\bibfield  {title} {\bibinfo {title} {White dwarf
  and subdwarf stars in the {Sloan Digital Sky Survey} {Data Release} 14},\
  }\href {https://doi.org/10.1093/mnras/stz960} {\bibfield  {journal} {\bibinfo
   {journal} {Monthly Notices of the Royal Astronomical Society}\ }\textbf
  {\bibinfo {volume} {486}},\ \bibinfo {pages} {2169} (\bibinfo {year}
  {2019})}\BibitemShut {NoStop}%
\bibitem [{\citenamefont {{Gaia Collaboration}}\ \emph
  {et~al.}(2016)\citenamefont {{Gaia Collaboration}}, \citenamefont {Prusti},
  \citenamefont {de~Bruijne}, \citenamefont {Brown}, \citenamefont {Vallenari},
  \citenamefont {Babusiaux}, \citenamefont {Bailer-Jones} \emph
  {et~al.}}]{GaiaCollab_2016}%
  \BibitemOpen
  \bibfield  {author} {\bibinfo {author} {\bibnamefont {{Gaia Collaboration}}},
  \bibinfo {author} {\bibfnamefont {T.}~\bibnamefont {Prusti}}, \bibinfo
  {author} {\bibfnamefont {J.~H.~J.}\ \bibnamefont {de~Bruijne}}, \bibinfo
  {author} {\bibfnamefont {A.~G.~A.}\ \bibnamefont {Brown}}, \bibinfo {author}
  {\bibfnamefont {A.}~\bibnamefont {Vallenari}}, \bibinfo {author}
  {\bibfnamefont {C.}~\bibnamefont {Babusiaux}}, \bibinfo {author}
  {\bibfnamefont {C.~A.~L.}\ \bibnamefont {Bailer-Jones}}, \emph {et~al.},\
  }\bibfield  {title} {\bibinfo {title} {The {Gaia} mission},\ }\href
  {https://doi.org/10.1051/0004-6361/201629272} {\bibfield  {journal} {\bibinfo
   {journal} {Astronomy \& Astrophysics}\ }\textbf {\bibinfo {volume} {595}},\
  \bibinfo {pages} {A1} (\bibinfo {year} {2016})},\ \Eprint
  {https://arxiv.org/abs/1609.04153} {arXiv:1609.04153} \BibitemShut {NoStop}%
\bibitem [{\citenamefont {Tremblay}\ \emph {et~al.}(2017)\citenamefont
  {Tremblay}, \citenamefont {Gentile-Fusillo}, \citenamefont {Raddi},
  \citenamefont {Jordan}, \citenamefont {Besson}, \citenamefont {G{\"a}nsicke},
  \citenamefont {Parsons}, \citenamefont {Koester}, \citenamefont {Marsh},
  \citenamefont {Bohlin}, \citenamefont {Kalirai},\ and\ \citenamefont
  {Deustua}}]{Tremblay_2017}%
  \BibitemOpen
  \bibfield  {author} {\bibinfo {author} {\bibfnamefont {P.-E.}\ \bibnamefont
  {Tremblay}}, \bibinfo {author} {\bibfnamefont {N.}~\bibnamefont
  {Gentile-Fusillo}}, \bibinfo {author} {\bibfnamefont {R.}~\bibnamefont
  {Raddi}}, \bibinfo {author} {\bibfnamefont {S.}~\bibnamefont {Jordan}},
  \bibinfo {author} {\bibfnamefont {C.}~\bibnamefont {Besson}}, \bibinfo
  {author} {\bibfnamefont {B.~T.}\ \bibnamefont {G{\"a}nsicke}}, \bibinfo
  {author} {\bibfnamefont {S.~G.}\ \bibnamefont {Parsons}}, \bibinfo {author}
  {\bibfnamefont {D.}~\bibnamefont {Koester}}, \bibinfo {author} {\bibfnamefont
  {T.}~\bibnamefont {Marsh}}, \bibinfo {author} {\bibfnamefont
  {R.}~\bibnamefont {Bohlin}}, \bibinfo {author} {\bibfnamefont
  {J.}~\bibnamefont {Kalirai}},\ and\ \bibinfo {author} {\bibfnamefont
  {S.}~\bibnamefont {Deustua}},\ }\bibfield  {title} {\bibinfo {title} {{The
  Gaia DR1 mass--radius relation for white dwarfs}},\ }\href
  {https://doi.org/10.1093/mnras/stw2854} {\bibfield  {journal} {\bibinfo
  {journal} {Monthly Notices of the Royal Astronomical Society}\ }\textbf
  {\bibinfo {volume} {465}},\ \bibinfo {pages} {2849} (\bibinfo {year}
  {2017})},\ \Eprint {https://arxiv.org/abs/1611.00629} {arXiv:1611.00629}
  \BibitemShut {NoStop}%
\bibitem [{\citenamefont {Gentile~Fusillo}\ \emph {et~al.}(2019)\citenamefont
  {Gentile~Fusillo}, \citenamefont {Tremblay}, \citenamefont {G{\"a}nsicke},
  \citenamefont {Manser}, \citenamefont {Cunningham}, \citenamefont
  {Cukanovaite}, \citenamefont {Hollands}, \citenamefont {Marsh}, \citenamefont
  {Raddi}, \citenamefont {Jordan}, \citenamefont {Toonen}, \citenamefont
  {Geier}, \citenamefont {Barstow},\ and\ \citenamefont
  {Cummings}}]{Fusillo_2019}%
  \BibitemOpen
  \bibfield  {author} {\bibinfo {author} {\bibfnamefont {N.~P.}\ \bibnamefont
  {Gentile~Fusillo}}, \bibinfo {author} {\bibfnamefont {P.-E.}\ \bibnamefont
  {Tremblay}}, \bibinfo {author} {\bibfnamefont {B.~T.}\ \bibnamefont
  {G{\"a}nsicke}}, \bibinfo {author} {\bibfnamefont {C.~J.}\ \bibnamefont
  {Manser}}, \bibinfo {author} {\bibfnamefont {T.}~\bibnamefont {Cunningham}},
  \bibinfo {author} {\bibfnamefont {E.}~\bibnamefont {Cukanovaite}}, \bibinfo
  {author} {\bibfnamefont {M.}~\bibnamefont {Hollands}}, \bibinfo {author}
  {\bibfnamefont {T.}~\bibnamefont {Marsh}}, \bibinfo {author} {\bibfnamefont
  {R.}~\bibnamefont {Raddi}}, \bibinfo {author} {\bibfnamefont
  {S.}~\bibnamefont {Jordan}}, \bibinfo {author} {\bibfnamefont
  {S.}~\bibnamefont {Toonen}}, \bibinfo {author} {\bibfnamefont
  {S.}~\bibnamefont {Geier}}, \bibinfo {author} {\bibfnamefont
  {M.}~\bibnamefont {Barstow}},\ and\ \bibinfo {author} {\bibfnamefont {J.~D.}\
  \bibnamefont {Cummings}},\ }\bibfield  {title} {\bibinfo {title} {A {Gaia}
  data release 2 catalogue of white dwarfs and a comparison with {SDSS}},\
  }\href {https://doi.org/10.1093/mnras/sty3016} {\bibfield  {journal}
  {\bibinfo  {journal} {Monthly Notices of the Royal Astronomical Society}\
  }\textbf {\bibinfo {volume} {482}},\ \bibinfo {pages} {4570} (\bibinfo {year}
  {2019})},\ \Eprint {https://arxiv.org/abs/1807.03315} {arXiv:1807.03315
  [astro-ph.SR]} \BibitemShut {NoStop}%
\bibitem [{\citenamefont {{Gaia Collaboration}}\ \emph
  {et~al.}(2018)\citenamefont {{Gaia Collaboration}}, \citenamefont
  {Babusiaux}, \citenamefont {van Leeuwen}, \citenamefont {Barstow},
  \citenamefont {Jordi}, \citenamefont {Vallenari}, \citenamefont {Bossini},
  \citenamefont {Bressan} \emph {et~al.}}]{GaiaCollab_2018}%
  \BibitemOpen
  \bibfield  {author} {\bibinfo {author} {\bibnamefont {{Gaia Collaboration}}},
  \bibinfo {author} {\bibfnamefont {C.}~\bibnamefont {Babusiaux}}, \bibinfo
  {author} {\bibfnamefont {F.}~\bibnamefont {van Leeuwen}}, \bibinfo {author}
  {\bibfnamefont {M.~A.}\ \bibnamefont {Barstow}}, \bibinfo {author}
  {\bibfnamefont {C.}~\bibnamefont {Jordi}}, \bibinfo {author} {\bibfnamefont
  {A.}~\bibnamefont {Vallenari}}, \bibinfo {author} {\bibfnamefont
  {D.}~\bibnamefont {Bossini}}, \bibinfo {author} {\bibfnamefont
  {A.}~\bibnamefont {Bressan}}, \emph {et~al.},\ }\bibfield  {title} {\bibinfo
  {title} {{Gaia} data release 2: Observational {Hertzsprung-Russell}
  diagrams},\ }\href {https://doi.org/10.1051/0004-6361/201832843} {\bibfield
  {journal} {\bibinfo  {journal} {Astronomy \& Astrophysics}\ }\textbf
  {\bibinfo {volume} {616}},\ \bibinfo {pages} {A10} (\bibinfo {year}
  {2018})},\ \Eprint {https://arxiv.org/abs/1804.09378} {arXiv:1804.09378}
  \BibitemShut {NoStop}%
\bibitem [{\citenamefont {{Gaia Collaboration}}\ \emph
  {et~al.}(2021)\citenamefont {{Gaia Collaboration}}, \citenamefont {Smart},
  \citenamefont {Sarro}, \citenamefont {Rybizki}, \citenamefont {Reylé},
  \citenamefont {Robin}, \citenamefont {Hambly}, \citenamefont {Abbas} \emph
  {et~al.}}]{GaiaCollab_2021}%
  \BibitemOpen
  \bibfield  {author} {\bibinfo {author} {\bibnamefont {{Gaia Collaboration}}},
  \bibinfo {author} {\bibfnamefont {R.~L.}\ \bibnamefont {Smart}}, \bibinfo
  {author} {\bibfnamefont {L.~M.}\ \bibnamefont {Sarro}}, \bibinfo {author}
  {\bibfnamefont {J.}~\bibnamefont {Rybizki}}, \bibinfo {author} {\bibfnamefont
  {C.}~\bibnamefont {Reylé}}, \bibinfo {author} {\bibfnamefont {A.~C.}\
  \bibnamefont {Robin}}, \bibinfo {author} {\bibfnamefont {N.~C.}\ \bibnamefont
  {Hambly}}, \bibinfo {author} {\bibfnamefont {U.}~\bibnamefont {Abbas}}, \emph
  {et~al.},\ }\bibfield  {title} {\bibinfo {title} {{Gaia} early data release
  3: The {Gaia} catalogue of nearby stars},\ }\href
  {https://doi.org/10.1051/0004-6361/202039498} {\bibfield  {journal} {\bibinfo
   {journal} {Astronomy \& Astrophysics}\ }\textbf {\bibinfo {volume} {649}},\
  \bibinfo {pages} {A6} (\bibinfo {year} {2021})},\ \Eprint
  {https://arxiv.org/abs/2012.02061} {arXiv:2012.02061} \BibitemShut {NoStop}%
\bibitem [{\citenamefont {{Gaia Collaboration}}\ \emph
  {et~al.}(2023)\citenamefont {{Gaia Collaboration}}, \citenamefont
  {Vallenari}, \citenamefont {Brown}, \citenamefont {Prusti}, \citenamefont
  {de~Bruijne}, \citenamefont {Arenou}, \citenamefont {Babusiaux},
  \citenamefont {Biermann} \emph {et~al.}}]{GaiaCollab_2023}%
  \BibitemOpen
  \bibfield  {author} {\bibinfo {author} {\bibnamefont {{Gaia Collaboration}}},
  \bibinfo {author} {\bibfnamefont {A.}~\bibnamefont {Vallenari}}, \bibinfo
  {author} {\bibfnamefont {A.~G.~A.}\ \bibnamefont {Brown}}, \bibinfo {author}
  {\bibfnamefont {T.}~\bibnamefont {Prusti}}, \bibinfo {author} {\bibfnamefont
  {J.~H.~J.}\ \bibnamefont {de~Bruijne}}, \bibinfo {author} {\bibfnamefont
  {F.}~\bibnamefont {Arenou}}, \bibinfo {author} {\bibfnamefont
  {C.}~\bibnamefont {Babusiaux}}, \bibinfo {author} {\bibfnamefont
  {M.}~\bibnamefont {Biermann}}, \emph {et~al.},\ }\bibfield  {title} {\bibinfo
  {title} {{Gaia} data release 3: Summary of the content and survey
  properties},\ }\href {https://doi.org/10.1051/0004-6361/202243940} {\bibfield
   {journal} {\bibinfo  {journal} {Astronomy \& Astrophysics}\ }\textbf
  {\bibinfo {volume} {674}},\ \bibinfo {pages} {A1} (\bibinfo {year} {2023})},\
  \Eprint {https://arxiv.org/abs/2208.00211} {arXiv:2208.00211} \BibitemShut
  {NoStop}%
\bibitem [{\citenamefont {Hollands}\ \emph {et~al.}(2018)\citenamefont
  {Hollands}, \citenamefont {Tremblay}, \citenamefont {Gänsicke},
  \citenamefont {Gentile-Fusillo},\ and\ \citenamefont
  {Toonen}}]{Hollands_2018}%
  \BibitemOpen
  \bibfield  {author} {\bibinfo {author} {\bibfnamefont {M.~A.}\ \bibnamefont
  {Hollands}}, \bibinfo {author} {\bibfnamefont {P.-E.}\ \bibnamefont
  {Tremblay}}, \bibinfo {author} {\bibfnamefont {B.~T.}\ \bibnamefont
  {Gänsicke}}, \bibinfo {author} {\bibfnamefont {N.~P.}\ \bibnamefont
  {Gentile-Fusillo}},\ and\ \bibinfo {author} {\bibfnamefont {S.}~\bibnamefont
  {Toonen}},\ }\bibfield  {title} {\bibinfo {title} {The {Gaia} 20 pc white
  dwarf sample},\ }\href@noop {} {\bibfield  {journal} {\bibinfo  {journal}
  {Monthly Notices of the Royal Astronomical Society}\ }\textbf {\bibinfo
  {volume} {480}},\ \bibinfo {pages} {3942} (\bibinfo {year}
  {2018})}\BibitemShut {NoStop}%
\bibitem [{\citenamefont {Gentile~Fusillo}\ \emph {et~al.}(2021)\citenamefont
  {Gentile~Fusillo}, \citenamefont {Tremblay}, \citenamefont {Cukanovaite},
  \citenamefont {Vorontseva}, \citenamefont {Lallement}, \citenamefont
  {Hollands}, \citenamefont {Gänsicke}, \citenamefont {Burdge}, \citenamefont
  {McCleery},\ and\ \citenamefont {Jordan}}]{Fusillo_2021}%
  \BibitemOpen
  \bibfield  {author} {\bibinfo {author} {\bibfnamefont {N.~P.}\ \bibnamefont
  {Gentile~Fusillo}}, \bibinfo {author} {\bibfnamefont {P.-E.}\ \bibnamefont
  {Tremblay}}, \bibinfo {author} {\bibfnamefont {E.}~\bibnamefont
  {Cukanovaite}}, \bibinfo {author} {\bibfnamefont {A.}~\bibnamefont
  {Vorontseva}}, \bibinfo {author} {\bibfnamefont {R.}~\bibnamefont
  {Lallement}}, \bibinfo {author} {\bibfnamefont {M.}~\bibnamefont {Hollands}},
  \bibinfo {author} {\bibfnamefont {B.~T.}\ \bibnamefont {Gänsicke}}, \bibinfo
  {author} {\bibfnamefont {K.~B.}\ \bibnamefont {Burdge}}, \bibinfo {author}
  {\bibfnamefont {J.}~\bibnamefont {McCleery}},\ and\ \bibinfo {author}
  {\bibfnamefont {S.}~\bibnamefont {Jordan}},\ }\bibfield  {title} {\bibinfo
  {title} {A catalogue of white dwarfs in {Gaia} {EDR3}},\ }\href
  {https://doi.org/10.1093/mnras/stab2672} {\bibfield  {journal} {\bibinfo
  {journal} {Monthly Notices of the Royal Astronomical Society}\ }\textbf
  {\bibinfo {volume} {508}},\ \bibinfo {pages} {3877–3896} (\bibinfo {year}
  {2021})}\BibitemShut {NoStop}%
\bibitem [{\citenamefont {{Scholz}}(2022)}]{Scholz_2022}%
  \BibitemOpen
  \bibfield  {author} {\bibinfo {author} {\bibfnamefont {R.-D.}\ \bibnamefont
  {{Scholz}}},\ }\bibfield  {title} {\bibinfo {title} {{Astrometric and
  Photometric Verification of Faint Blue White Dwarfs in the Gaia Catalog of
  Nearby Stars}},\ }\href {https://doi.org/10.3847/2515-5172/ac5737} {\bibfield
   {journal} {\bibinfo  {journal} {Research Notes of the American Astronomical
  Society}\ }\textbf {\bibinfo {volume} {6}},\ \bibinfo {pages} {36} (\bibinfo
  {year} {2022})}\BibitemShut {NoStop}%
\bibitem [{\citenamefont {Cheng}\ \emph {et~al.}(2019)\citenamefont {Cheng},
  \citenamefont {Cummings},\ and\ \citenamefont {M{\'e}nard}}]{Cheng_2019}%
  \BibitemOpen
  \bibfield  {author} {\bibinfo {author} {\bibfnamefont {S.}~\bibnamefont
  {Cheng}}, \bibinfo {author} {\bibfnamefont {J.~D.}\ \bibnamefont
  {Cummings}},\ and\ \bibinfo {author} {\bibfnamefont {B.}~\bibnamefont
  {M{\'e}nard}},\ }\bibfield  {title} {\bibinfo {title} {A cooling anomaly of
  high-mass white dwarfs},\ }\href@noop {} {\bibfield  {journal} {\bibinfo
  {journal} {Astrophys. J.}\ }\textbf {\bibinfo {volume} {886}},\ \bibinfo
  {pages} {100} (\bibinfo {year} {2019})}\BibitemShut {NoStop}%
\bibitem [{\citenamefont {{Kilic}}\ \emph {et~al.}(2021)\citenamefont
  {{Kilic}}, \citenamefont {{Bergeron}}, \citenamefont {{Blouin}},\ and\
  \citenamefont {{B{\'e}dard}}}]{Kilic_2021}%
  \BibitemOpen
  \bibfield  {author} {\bibinfo {author} {\bibfnamefont {M.}~\bibnamefont
  {{Kilic}}}, \bibinfo {author} {\bibfnamefont {P.}~\bibnamefont {{Bergeron}}},
  \bibinfo {author} {\bibfnamefont {S.}~\bibnamefont {{Blouin}}},\ and\
  \bibinfo {author} {\bibfnamefont {A.}~\bibnamefont {{B{\'e}dard}}},\
  }\bibfield  {title} {\bibinfo {title} {{The most massive white dwarfs in the
  solar neighbourhood}},\ }\href {https://doi.org/10.1093/mnras/stab767}
  {\bibfield  {journal} {\bibinfo  {journal} {Monthly Notices of the Royal
  Astronomical Society}\ }\textbf {\bibinfo {volume} {503}},\ \bibinfo {pages}
  {5397} (\bibinfo {year} {2021})}\BibitemShut {NoStop}%
\bibitem [{\citenamefont {Bergeron}\ \emph {et~al.}(2022)\citenamefont
  {Bergeron}, \citenamefont {Kilic}, \citenamefont {Blouin}, \citenamefont
  {B{\'e}dard}, \citenamefont {Leggett},\ and\ \citenamefont
  {Brown}}]{Bergeron_2022}%
  \BibitemOpen
  \bibfield  {author} {\bibinfo {author} {\bibfnamefont {P.}~\bibnamefont
  {Bergeron}}, \bibinfo {author} {\bibfnamefont {M.}~\bibnamefont {Kilic}},
  \bibinfo {author} {\bibfnamefont {S.}~\bibnamefont {Blouin}}, \bibinfo
  {author} {\bibfnamefont {A.}~\bibnamefont {B{\'e}dard}}, \bibinfo {author}
  {\bibfnamefont {S.~K.}\ \bibnamefont {Leggett}},\ and\ \bibinfo {author}
  {\bibfnamefont {W.~R.}\ \bibnamefont {Brown}},\ }\bibfield  {title} {\bibinfo
  {title} {On the nature of ultracool white dwarfs: Not so cool after all},\
  }\href {https://doi.org/10.3847/1538-4357/ac76c7} {\bibfield  {journal}
  {\bibinfo  {journal} {The Astrophysical Journal}\ }\textbf {\bibinfo {volume}
  {934}},\ \bibinfo {pages} {36} (\bibinfo {year} {2022})},\ \Eprint
  {https://arxiv.org/abs/2206.03174} {arXiv:2206.03174 [astro-ph.SR]}
  \BibitemShut {NoStop}%
\bibitem [{\citenamefont {{Althaus}}\ \emph {et~al.}(2022)\citenamefont
  {{Althaus}}, \citenamefont {{Camisassa}}, \citenamefont {{Torres}},
  \citenamefont {{Battich}}, \citenamefont {{C{\'o}rsico}}, \citenamefont
  {{Rebassa-Mansergas}},\ and\ \citenamefont {{Raddi}}}]{Althaus_2022}%
  \BibitemOpen
  \bibfield  {author} {\bibinfo {author} {\bibfnamefont {L.~G.}\ \bibnamefont
  {{Althaus}}}, \bibinfo {author} {\bibfnamefont {M.~E.}\ \bibnamefont
  {{Camisassa}}}, \bibinfo {author} {\bibfnamefont {S.}~\bibnamefont
  {{Torres}}}, \bibinfo {author} {\bibfnamefont {T.}~\bibnamefont {{Battich}}},
  \bibinfo {author} {\bibfnamefont {A.~H.}\ \bibnamefont {{C{\'o}rsico}}},
  \bibinfo {author} {\bibfnamefont {A.}~\bibnamefont {{Rebassa-Mansergas}}},\
  and\ \bibinfo {author} {\bibfnamefont {R.}~\bibnamefont {{Raddi}}},\
  }\bibfield  {title} {\bibinfo {title} {{Structure and evolution of
  ultra-massive white dwarfs in general relativity}},\ }\href
  {https://doi.org/10.1051/0004-6361/202244604} {\bibfield  {journal} {\bibinfo
   {journal} {Astronomy \& Astrophysics}\ }\textbf {\bibinfo {volume} {668}},\
  \bibinfo {eid} {A58} (\bibinfo {year} {2022})},\ \Eprint
  {https://arxiv.org/abs/2208.14144} {arXiv:2208.14144 [astro-ph.SR]}
  \BibitemShut {NoStop}%
\bibitem [{\citenamefont {Kilic}\ \emph {et~al.}(2018)\citenamefont {Kilic},
  \citenamefont {Hambly}, \citenamefont {Bergeron}, \citenamefont
  {Genest-Beaulieu},\ and\ \citenamefont {Rowell}}]{Kilic_2018}%
  \BibitemOpen
  \bibfield  {author} {\bibinfo {author} {\bibfnamefont {M.}~\bibnamefont
  {Kilic}}, \bibinfo {author} {\bibfnamefont {N.~C.}\ \bibnamefont {Hambly}},
  \bibinfo {author} {\bibfnamefont {P.}~\bibnamefont {Bergeron}}, \bibinfo
  {author} {\bibfnamefont {C.}~\bibnamefont {Genest-Beaulieu}},\ and\ \bibinfo
  {author} {\bibfnamefont {N.}~\bibnamefont {Rowell}},\ }\bibfield  {title}
  {\bibinfo {title} {Gaia reveals evidence for merged white dwarfs},\ }\href
  {https://doi.org/10.1093/mnrasl/sly110} {\bibfield  {journal} {\bibinfo
  {journal} {Monthly Notices of the Royal Astronomical Society: Letters}\
  }\textbf {\bibinfo {volume} {479}},\ \bibinfo {pages} {L113} (\bibinfo {year}
  {2018})}\BibitemShut {NoStop}%
\bibitem [{\citenamefont {Cheng}\ \emph {et~al.}(2020)\citenamefont {Cheng},
  \citenamefont {Cummings}, \citenamefont {Ménard},\ and\ \citenamefont
  {Toonen}}]{Cheng_2020}%
  \BibitemOpen
  \bibfield  {author} {\bibinfo {author} {\bibfnamefont {S.}~\bibnamefont
  {Cheng}}, \bibinfo {author} {\bibfnamefont {J.~D.}\ \bibnamefont {Cummings}},
  \bibinfo {author} {\bibfnamefont {B.}~\bibnamefont {Ménard}},\ and\ \bibinfo
  {author} {\bibfnamefont {S.}~\bibnamefont {Toonen}},\ }\bibfield  {title}
  {\bibinfo {title} {Double white dwarf merger products among high-mass white
  dwarfs},\ }\href {https://doi.org/10.3847/1538-4357/ab733c} {\bibfield
  {journal} {\bibinfo  {journal} {The Astrophysical Journal}\ }\textbf
  {\bibinfo {volume} {891}},\ \bibinfo {pages} {160} (\bibinfo {year}
  {2020})}\BibitemShut {NoStop}%
\bibitem [{\citenamefont {Sousa}\ \emph {et~al.}(2022)\citenamefont {Sousa},
  \citenamefont {Coelho}, \citenamefont {de~Araujo}, \citenamefont {Kepler},\
  and\ \citenamefont {Rueda}}]{Sousa_2022}%
  \BibitemOpen
  \bibfield  {author} {\bibinfo {author} {\bibfnamefont {M.~F.}\ \bibnamefont
  {Sousa}}, \bibinfo {author} {\bibfnamefont {J.~G.}\ \bibnamefont {Coelho}},
  \bibinfo {author} {\bibfnamefont {J.~C.~N.}\ \bibnamefont {de~Araujo}},
  \bibinfo {author} {\bibfnamefont {S.~O.}\ \bibnamefont {Kepler}},\ and\
  \bibinfo {author} {\bibfnamefont {J.~A.}\ \bibnamefont {Rueda}},\ }\bibfield
  {title} {\bibinfo {title} {The double white dwarf merger progenitors of {SDSS
  J2211+1136} and {ZTF J1901+1458}},\ }\href
  {https://doi.org/10.3847/1538-4357/aca015} {\bibfield  {journal} {\bibinfo
  {journal} {The Astrophysical Journal}\ }\textbf {\bibinfo {volume} {941}},\
  \bibinfo {pages} {28} (\bibinfo {year} {2022})}\BibitemShut {NoStop}%
\bibitem [{\citenamefont {Kilic}\ \emph {et~al.}(2022)\citenamefont {Kilic},
  \citenamefont {Moss}, \citenamefont {Kosakowski}, \citenamefont {Bergeron},
  \citenamefont {Conly}, \citenamefont {Brown}, \citenamefont {Toonen},
  \citenamefont {Williams},\ and\ \citenamefont {Dufour}}]{Kilic_2022}%
  \BibitemOpen
  \bibfield  {author} {\bibinfo {author} {\bibfnamefont {M.}~\bibnamefont
  {Kilic}}, \bibinfo {author} {\bibfnamefont {A.~G.}\ \bibnamefont {Moss}},
  \bibinfo {author} {\bibfnamefont {A.}~\bibnamefont {Kosakowski}}, \bibinfo
  {author} {\bibfnamefont {P.}~\bibnamefont {Bergeron}}, \bibinfo {author}
  {\bibfnamefont {A.~A.}\ \bibnamefont {Conly}}, \bibinfo {author}
  {\bibfnamefont {W.~R.}\ \bibnamefont {Brown}}, \bibinfo {author}
  {\bibfnamefont {S.}~\bibnamefont {Toonen}}, \bibinfo {author} {\bibfnamefont
  {K.~A.}\ \bibnamefont {Williams}},\ and\ \bibinfo {author} {\bibfnamefont
  {P.}~\bibnamefont {Dufour}},\ }\bibfield  {title} {\bibinfo {title} {The
  merger fraction of ultramassive white dwarfs},\ }\href
  {https://doi.org/10.1093/mnras/stac3182} {\bibfield  {journal} {\bibinfo
  {journal} {Monthly Notices of the Royal Astronomical Society}\ }\textbf
  {\bibinfo {volume} {518}},\ \bibinfo {pages} {2341–2353} (\bibinfo {year}
  {2022})}\BibitemShut {NoStop}%
\bibitem [{\citenamefont {Leung}\ \emph {et~al.}(2013)\citenamefont {Leung},
  \citenamefont {Chu}, \citenamefont {Lin},\ and\ \citenamefont
  {Wong}}]{Leung_2013}%
  \BibitemOpen
  \bibfield  {author} {\bibinfo {author} {\bibfnamefont {S.-C.}\ \bibnamefont
  {Leung}}, \bibinfo {author} {\bibfnamefont {M.-C.}\ \bibnamefont {Chu}},
  \bibinfo {author} {\bibfnamefont {L.-M.}\ \bibnamefont {Lin}},\ and\ \bibinfo
  {author} {\bibfnamefont {K.-W.}\ \bibnamefont {Wong}},\ }\bibfield  {title}
  {\bibinfo {title} {Dark-matter admixed white dwarfs},\ }\href
  {https://doi.org/10.1103/physrevd.87.123506} {\bibfield  {journal} {\bibinfo
  {journal} {Physical Review D}\ }\textbf {\bibinfo {volume} {87}},\ \bibinfo
  {pages} {123506} (\bibinfo {year} {2013})},\ \Eprint
  {https://arxiv.org/abs/1305.6142} {arXiv:1305.6142} \BibitemShut {NoStop}%
\bibitem [{\citenamefont {Carvalho}\ \emph {et~al.}(2025)\citenamefont
  {Carvalho}, \citenamefont {Arbañil},\ and\ \citenamefont
  {Coelho}}]{Carvalho_2025}%
  \BibitemOpen
  \bibfield  {author} {\bibinfo {author} {\bibfnamefont {G.~A.}\ \bibnamefont
  {Carvalho}}, \bibinfo {author} {\bibfnamefont {J.~D.}\ \bibnamefont
  {Arbañil}},\ and\ \bibinfo {author} {\bibfnamefont {J.~G.}\ \bibnamefont
  {Coelho}},\ }\bibfield  {title} {\bibinfo {title} {Effects of light-mass
  fermionic dark matter on the equilibrium and stability of white dwarfs},\
  }\href {https://doi.org/10.1103/msby-sfdb} {\bibfield  {journal} {\bibinfo
  {journal} {Physical Review D}\ }\textbf {\bibinfo {volume} {112}},\ \bibinfo
  {pages} {044047} (\bibinfo {year} {2025})},\ \Eprint
  {https://arxiv.org/abs/2508.10002} {arXiv:2508.10002} \BibitemShut {NoStop}%
\bibitem [{\citenamefont {Bertone}\ and\ \citenamefont
  {Fairbairn}(2008)}]{Bertone_2008}%
  \BibitemOpen
  \bibfield  {author} {\bibinfo {author} {\bibfnamefont {G.}~\bibnamefont
  {Bertone}}\ and\ \bibinfo {author} {\bibfnamefont {M.}~\bibnamefont
  {Fairbairn}},\ }\bibfield  {title} {\bibinfo {title} {Compact stars as dark
  matter probes},\ }\href {https://doi.org/10.1103/PhysRevD.77.043515}
  {\bibfield  {journal} {\bibinfo  {journal} {Physical Review D}\ }\textbf
  {\bibinfo {volume} {77}},\ \bibinfo {pages} {043515} (\bibinfo {year}
  {2008})},\ \Eprint {https://arxiv.org/abs/0709.1485} {arXiv:0709.1485
  [astro-ph]} \BibitemShut {NoStop}%
\bibitem [{\citenamefont {Dasgupta}\ \emph {et~al.}(2019)\citenamefont
  {Dasgupta}, \citenamefont {Gupta},\ and\ \citenamefont
  {Ray}}]{Dasgupta_2019}%
  \BibitemOpen
  \bibfield  {author} {\bibinfo {author} {\bibfnamefont {B.}~\bibnamefont
  {Dasgupta}}, \bibinfo {author} {\bibfnamefont {A.}~\bibnamefont {Gupta}},\
  and\ \bibinfo {author} {\bibfnamefont {A.}~\bibnamefont {Ray}},\ }\bibfield
  {title} {\bibinfo {title} {{Dark matter capture in celestial objects:
  Improved treatment of multiple scattering and updated constraints from white
  dwarfs}},\ }\href {https://doi.org/10.1088/1475-7516/2019/08/018} {\bibfield
  {journal} {\bibinfo  {journal} {J. Cosmol. Astropart. Phys.}\ }\textbf
  {\bibinfo {volume} {2019}}\bibfield  {number} {\bibinfo  {number} { (08)},\
  \bibinfo {pages} {018}},\ }\Eprint {https://arxiv.org/abs/1906.04204}
  {arXiv:1906.04204} \BibitemShut {NoStop}%
\bibitem [{\citenamefont {Bell}\ \emph {et~al.}(2021)\citenamefont {Bell},
  \citenamefont {Busoni}, \citenamefont {Ramirez-Quezada}, \citenamefont
  {Robles},\ and\ \citenamefont {Virgato}}]{Bell_2021}%
  \BibitemOpen
  \bibfield  {author} {\bibinfo {author} {\bibfnamefont {N.~F.}\ \bibnamefont
  {Bell}}, \bibinfo {author} {\bibfnamefont {G.}~\bibnamefont {Busoni}},
  \bibinfo {author} {\bibfnamefont {M.~E.}\ \bibnamefont {Ramirez-Quezada}},
  \bibinfo {author} {\bibfnamefont {S.}~\bibnamefont {Robles}},\ and\ \bibinfo
  {author} {\bibfnamefont {M.}~\bibnamefont {Virgato}},\ }\bibfield  {title}
  {\bibinfo {title} {{Improved treatment of dark matter capture in white
  dwarfs}},\ }\href {https://doi.org/10.1088/1475-7516/2021/10/083} {\bibfield
  {journal} {\bibinfo  {journal} {J. Cosmol. Astropart. Phys.}\ }\textbf
  {\bibinfo {volume} {2021}}\bibfield  {number} {\bibinfo  {number} { (10)},\
  \bibinfo {pages} {083}},\ }\Eprint {https://arxiv.org/abs/2104.14367}
  {arXiv:2104.14367} \BibitemShut {NoStop}%
\bibitem [{\citenamefont {Bramante}(2015)}]{Bramante_2015}%
  \BibitemOpen
  \bibfield  {author} {\bibinfo {author} {\bibfnamefont {J.}~\bibnamefont
  {Bramante}},\ }\bibfield  {title} {\bibinfo {title} {Dark matter ignition of
  type {Ia} supernovae},\ }\href
  {https://doi.org/10.1103/PhysRevLett.115.141301} {\bibfield  {journal}
  {\bibinfo  {journal} {Physical Review Letters}\ }\textbf {\bibinfo {volume}
  {115}},\ \bibinfo {pages} {141301} (\bibinfo {year} {2015})},\ \Eprint
  {https://arxiv.org/abs/1505.07464} {arXiv:1505.07464 [hep-ph]} \BibitemShut
  {NoStop}%
\bibitem [{\citenamefont {Graham}\ \emph {et~al.}(2018)\citenamefont {Graham},
  \citenamefont {Janish}, \citenamefont {Narayan}, \citenamefont {Rajendran},\
  and\ \citenamefont {Riggins}}]{Graham_2018}%
  \BibitemOpen
  \bibfield  {author} {\bibinfo {author} {\bibfnamefont {P.~W.}\ \bibnamefont
  {Graham}}, \bibinfo {author} {\bibfnamefont {R.}~\bibnamefont {Janish}},
  \bibinfo {author} {\bibfnamefont {V.}~\bibnamefont {Narayan}}, \bibinfo
  {author} {\bibfnamefont {S.}~\bibnamefont {Rajendran}},\ and\ \bibinfo
  {author} {\bibfnamefont {P.}~\bibnamefont {Riggins}},\ }\bibfield  {title}
  {\bibinfo {title} {{White dwarfs as dark matter detectors}},\ }\href
  {https://doi.org/10.1103/PhysRevD.98.115027} {\bibfield  {journal} {\bibinfo
  {journal} {Phys. Rev. D}\ }\textbf {\bibinfo {volume} {98}},\ \bibinfo
  {pages} {115027} (\bibinfo {year} {2018})},\ \Eprint
  {https://arxiv.org/abs/1805.07381} {arXiv:1805.07381} \BibitemShut {NoStop}%
\bibitem [{\citenamefont {Acevedo}\ and\ \citenamefont
  {Bramante}(2019)}]{Acevedo_2019}%
  \BibitemOpen
  \bibfield  {author} {\bibinfo {author} {\bibfnamefont {J.~F.}\ \bibnamefont
  {Acevedo}}\ and\ \bibinfo {author} {\bibfnamefont {J.}~\bibnamefont
  {Bramante}},\ }\bibfield  {title} {\bibinfo {title} {{Supernovae sparked by
  dark matter in white dwarfs}},\ }\href
  {https://doi.org/10.1103/PhysRevD.100.043020} {\bibfield  {journal} {\bibinfo
   {journal} {Phys. Rev. D}\ }\textbf {\bibinfo {volume} {100}},\ \bibinfo
  {pages} {043020} (\bibinfo {year} {2019})},\ \Eprint
  {https://arxiv.org/abs/1904.11993} {arXiv:1904.11993} \BibitemShut {NoStop}%
\bibitem [{\citenamefont {Steigerwald}\ \emph {et~al.}(2022)\citenamefont
  {Steigerwald}, \citenamefont {Marra},\ and\ \citenamefont
  {Profumo}}]{Steigerwald_2022}%
  \BibitemOpen
  \bibfield  {author} {\bibinfo {author} {\bibfnamefont {H.}~\bibnamefont
  {Steigerwald}}, \bibinfo {author} {\bibfnamefont {V.}~\bibnamefont {Marra}},\
  and\ \bibinfo {author} {\bibfnamefont {S.}~\bibnamefont {Profumo}},\
  }\bibfield  {title} {\bibinfo {title} {{Revisiting constraints on asymmetric
  dark matter from collapse in white dwarf stars}},\ }\href
  {https://doi.org/10.1103/PhysRevD.105.083507} {\bibfield  {journal} {\bibinfo
   {journal} {Phys. Rev. D}\ }\textbf {\bibinfo {volume} {105}},\ \bibinfo
  {pages} {083507} (\bibinfo {year} {2022})},\ \Eprint
  {https://arxiv.org/abs/2203.09054} {arXiv:2203.09054} \BibitemShut {NoStop}%
\bibitem [{\citenamefont {Castelo~Mourelle}\ \emph {et~al.}(2026)\citenamefont
  {Castelo~Mourelle}, \citenamefont {Sanchis-Gual}, \citenamefont {Font},\ and\
  \citenamefont {Calder{\'o}n~Bustillo}}]{CasteloMourelle_2026}%
  \BibitemOpen
  \bibfield  {author} {\bibinfo {author} {\bibfnamefont {J.}~\bibnamefont
  {Castelo~Mourelle}}, \bibinfo {author} {\bibfnamefont {N.}~\bibnamefont
  {Sanchis-Gual}}, \bibinfo {author} {\bibfnamefont {J.~A.}\ \bibnamefont
  {Font}},\ and\ \bibinfo {author} {\bibfnamefont {J.}~\bibnamefont
  {Calder{\'o}n~Bustillo}},\ }\bibfield  {title} {\bibinfo {title} {{Testing
  bosonic dark matter through white dwarf mass measurements}},\ }\href
  {https://doi.org/10.1103/ktdz-dhjp} {\bibfield  {journal} {\bibinfo
  {journal} {Phys. Rev. D}\ }\textbf {\bibinfo {volume} {113}},\ \bibinfo
  {pages} {023049} (\bibinfo {year} {2026})},\ \Eprint
  {https://arxiv.org/abs/2511.00104} {arXiv:2511.00104 [astro-ph.HE]}
  \BibitemShut {NoStop}%
\bibitem [{\citenamefont {Narain}\ \emph {et~al.}(2006)\citenamefont {Narain},
  \citenamefont {Schaffner-Bielich},\ and\ \citenamefont
  {Mishustin}}]{Narain_2006}%
  \BibitemOpen
  \bibfield  {author} {\bibinfo {author} {\bibfnamefont {G.}~\bibnamefont
  {Narain}}, \bibinfo {author} {\bibfnamefont {J.}~\bibnamefont
  {Schaffner-Bielich}},\ and\ \bibinfo {author} {\bibfnamefont {I.~N.}\
  \bibnamefont {Mishustin}},\ }\bibfield  {title} {\bibinfo {title} {{Compact
  stars made of fermionic dark matter}},\ }\href
  {https://doi.org/10.1103/PhysRevD.74.063003} {\bibfield  {journal} {\bibinfo
  {journal} {Phys. Rev. D}\ }\textbf {\bibinfo {volume} {74}},\ \bibinfo
  {pages} {063003} (\bibinfo {year} {2006})},\ \Eprint
  {https://arxiv.org/abs/astro-ph/0605724} {arXiv:astro-ph/0605724}
  \BibitemShut {NoStop}%
\bibitem [{\citenamefont {Potekhin}(2014)}]{Potekhin_2014}%
  \BibitemOpen
  \bibfield  {author} {\bibinfo {author} {\bibfnamefont {A.~Y.}\ \bibnamefont
  {Potekhin}},\ }\bibfield  {title} {\bibinfo {title} {{Atmospheres and
  radiating surfaces of neutron stars}},\ }\href
  {https://doi.org/10.3367/UFNe.0184.201408a.0793} {\bibfield  {journal}
  {\bibinfo  {journal} {Phys. Usp.}\ }\textbf {\bibinfo {volume} {57}},\
  \bibinfo {pages} {735} (\bibinfo {year} {2014})},\ \Eprint
  {https://arxiv.org/abs/1403.0074} {arXiv:1403.0074 [astro-ph.SR]}
  \BibitemShut {NoStop}%
\bibitem [{\citenamefont {Sahoo}\ \emph {et~al.}(2026)\citenamefont {Sahoo},
  \citenamefont {Mukhopadhyay},\ and\ \citenamefont {Bhuyan}}]{Sahoo_2026}%
  \BibitemOpen
  \bibfield  {author} {\bibinfo {author} {\bibfnamefont {R.}~\bibnamefont
  {Sahoo}}, \bibinfo {author} {\bibfnamefont {S.}~\bibnamefont
  {Mukhopadhyay}},\ and\ \bibinfo {author} {\bibfnamefont {M.}~\bibnamefont
  {Bhuyan}},\ }\bibfield  {title} {\bibinfo {title} {{Dark matter admixed white
  dwarfs: A single-fluid approach}},\ }\href
  {https://doi.org/10.1103/3jty-sfct} {\bibfield  {journal} {\bibinfo
  {journal} {Physical Review D}\ }\textbf {\bibinfo {volume} {113}},\ \bibinfo
  {pages} {123005} (\bibinfo {year} {2026})},\ \Eprint
  {https://arxiv.org/abs/2511.17120} {arXiv:2511.17120} \BibitemShut {NoStop}%
\bibitem [{\citenamefont {Althaus}\ \emph {et~al.}(2010)\citenamefont
  {Althaus}, \citenamefont {C{\'o}rsico}, \citenamefont {Isern},\ and\
  \citenamefont {Garc{\'i}a-Berro}}]{Althaus_2010}%
  \BibitemOpen
  \bibfield  {author} {\bibinfo {author} {\bibfnamefont {L.~G.}\ \bibnamefont
  {Althaus}}, \bibinfo {author} {\bibfnamefont {A.~H.}\ \bibnamefont
  {C{\'o}rsico}}, \bibinfo {author} {\bibfnamefont {J.}~\bibnamefont {Isern}},\
  and\ \bibinfo {author} {\bibfnamefont {E.}~\bibnamefont {Garc{\'i}a-Berro}},\
  }\bibfield  {title} {\bibinfo {title} {Evolutionary and pulsational
  properties of white dwarf stars},\ }\href
  {https://doi.org/10.1007/s00159-010-0033-1} {\bibfield  {journal} {\bibinfo
  {journal} {The Astronomy and Astrophysics Review}\ }\textbf {\bibinfo
  {volume} {18}},\ \bibinfo {pages} {471} (\bibinfo {year} {2010})},\ \Eprint
  {https://arxiv.org/abs/1007.2659} {arXiv:1007.2659 [astro-ph.SR]}
  \BibitemShut {NoStop}%
\bibitem [{\citenamefont {Hooper}\ \emph {et~al.}(2010)\citenamefont {Hooper},
  \citenamefont {Spolyar}, \citenamefont {Vallinotto},\ and\ \citenamefont
  {Gnedin}}]{Hooper_2010}%
  \BibitemOpen
  \bibfield  {author} {\bibinfo {author} {\bibfnamefont {D.}~\bibnamefont
  {Hooper}}, \bibinfo {author} {\bibfnamefont {D.}~\bibnamefont {Spolyar}},
  \bibinfo {author} {\bibfnamefont {A.}~\bibnamefont {Vallinotto}},\ and\
  \bibinfo {author} {\bibfnamefont {N.~Y.}\ \bibnamefont {Gnedin}},\ }\bibfield
   {title} {\bibinfo {title} {Inelastic dark matter as an efficient fuel for
  compact stars},\ }\href {https://doi.org/10.1103/PhysRevD.81.103531}
  {\bibfield  {journal} {\bibinfo  {journal} {Physical Review D}\ }\textbf
  {\bibinfo {volume} {81}},\ \bibinfo {pages} {103531} (\bibinfo {year}
  {2010})},\ \Eprint {https://arxiv.org/abs/1002.0005} {arXiv:1002.0005
  [hep-ph]} \BibitemShut {NoStop}%
\bibitem [{\citenamefont {Bell}\ \emph {et~al.}(2024)\citenamefont {Bell},
  \citenamefont {Busoni}, \citenamefont {Robles},\ and\ \citenamefont
  {Virgato}}]{Bell_2024}%
  \BibitemOpen
  \bibfield  {author} {\bibinfo {author} {\bibfnamefont {N.~F.}\ \bibnamefont
  {Bell}}, \bibinfo {author} {\bibfnamefont {G.}~\bibnamefont {Busoni}},
  \bibinfo {author} {\bibfnamefont {S.}~\bibnamefont {Robles}},\ and\ \bibinfo
  {author} {\bibfnamefont {M.}~\bibnamefont {Virgato}},\ }\bibfield  {title}
  {\bibinfo {title} {Heavy dark matter in white dwarfs: multiple-scattering
  capture and thermalization},\ }\href
  {https://doi.org/10.1088/1475-7516/2024/07/051} {\bibfield  {journal}
  {\bibinfo  {journal} {Journal of Cosmology and Astroparticle Physics}\
  }\textbf {\bibinfo {volume} {2024}}\bibfield  {number} {\bibinfo  {number} {
  (07)},\ \bibinfo {pages} {051}},\ }\Eprint {https://arxiv.org/abs/2404.16272}
  {arXiv:2404.16272 [hep-ph]} \BibitemShut {NoStop}%
\bibitem [{\citenamefont {B{\'e}dard}\ \emph {et~al.}(2020)\citenamefont
  {B{\'e}dard}, \citenamefont {Bergeron}, \citenamefont {Brassard},\ and\
  \citenamefont {Fontaine}}]{Bedard_2020}%
  \BibitemOpen
  \bibfield  {author} {\bibinfo {author} {\bibfnamefont {A.}~\bibnamefont
  {B{\'e}dard}}, \bibinfo {author} {\bibfnamefont {P.}~\bibnamefont
  {Bergeron}}, \bibinfo {author} {\bibfnamefont {P.}~\bibnamefont {Brassard}},\
  and\ \bibinfo {author} {\bibfnamefont {G.}~\bibnamefont {Fontaine}},\
  }\bibfield  {title} {\bibinfo {title} {{On the spectral evolution of hot
  white dwarf stars. I. A detailed model atmosphere analysis of hot white
  dwarfs from SDSS DR12}},\ }\href {https://doi.org/10.3847/1538-4357/abafbe}
  {\bibfield  {journal} {\bibinfo  {journal} {The Astrophysical Journal}\
  }\textbf {\bibinfo {volume} {901}},\ \bibinfo {pages} {93} (\bibinfo {year}
  {2020})},\ \Eprint {https://arxiv.org/abs/2008.07469} {arXiv:2008.07469}
  \BibitemShut {NoStop}%
\bibitem [{\citenamefont {Sivia}\ and\ \citenamefont
  {Skilling}(2006)}]{Sivia_2006}%
  \BibitemOpen
  \bibfield  {author} {\bibinfo {author} {\bibfnamefont {D.~S.}\ \bibnamefont
  {Sivia}}\ and\ \bibinfo {author} {\bibfnamefont {J.}~\bibnamefont
  {Skilling}},\ }\href {https://doi.org/10.1093/oso/9780198568315.001.0001}
  {\emph {\bibinfo {title} {Data Analysis: A Bayesian Tutorial}}},\ \bibinfo
  {edition} {2nd}\ ed.\ (\bibinfo  {publisher} {Oxford University Press},\
  \bibinfo {year} {2006})\BibitemShut {NoStop}%
\bibitem [{\citenamefont {Trotta}(2008)}]{Trotta_2008}%
  \BibitemOpen
  \bibfield  {author} {\bibinfo {author} {\bibfnamefont {R.}~\bibnamefont
  {Trotta}},\ }\bibfield  {title} {\bibinfo {title} {{Bayes in the sky:
  Bayesian inference and model selection in cosmology}},\ }\href
  {https://doi.org/10.1080/00107510802066753} {\bibfield  {journal} {\bibinfo
  {journal} {Contemporary Physics}\ }\textbf {\bibinfo {volume} {49}},\
  \bibinfo {pages} {71} (\bibinfo {year} {2008})},\ \Eprint
  {https://arxiv.org/abs/0803.4089} {arXiv:0803.4089} \BibitemShut {NoStop}%
\bibitem [{\citenamefont {Gelman}\ \emph {et~al.}(2013)\citenamefont {Gelman},
  \citenamefont {Carlin}, \citenamefont {Stern}, \citenamefont {Dunson},
  \citenamefont {Vehtari},\ and\ \citenamefont {Rubin}}]{Gelman_2013}%
  \BibitemOpen
  \bibfield  {author} {\bibinfo {author} {\bibfnamefont {A.}~\bibnamefont
  {Gelman}}, \bibinfo {author} {\bibfnamefont {J.~B.}\ \bibnamefont {Carlin}},
  \bibinfo {author} {\bibfnamefont {H.~S.}\ \bibnamefont {Stern}}, \bibinfo
  {author} {\bibfnamefont {D.~B.}\ \bibnamefont {Dunson}}, \bibinfo {author}
  {\bibfnamefont {A.}~\bibnamefont {Vehtari}},\ and\ \bibinfo {author}
  {\bibfnamefont {D.~B.}\ \bibnamefont {Rubin}},\ }\href
  {https://doi.org/10.1201/b16018} {\emph {\bibinfo {title} {{Bayesian Data
  Analysis}}}},\ \bibinfo {edition} {3rd}\ ed.\ (\bibinfo  {publisher} {Chapman
  and Hall/CRC},\ \bibinfo {year} {2013})\BibitemShut {NoStop}%
\bibitem [{\citenamefont {Hamada}\ and\ \citenamefont
  {Salpeter}(1961)}]{Hamada_1961}%
  \BibitemOpen
  \bibfield  {author} {\bibinfo {author} {\bibfnamefont {T.}~\bibnamefont
  {Hamada}}\ and\ \bibinfo {author} {\bibfnamefont {E.~E.}\ \bibnamefont
  {Salpeter}},\ }\bibfield  {title} {\bibinfo {title} {{Models for
  zero-temperature stars}},\ }\href {https://doi.org/10.1086/147195} {\bibfield
   {journal} {\bibinfo  {journal} {The Astrophysical Journal}\ }\textbf
  {\bibinfo {volume} {134}},\ \bibinfo {pages} {683} (\bibinfo {year}
  {1961})}\BibitemShut {NoStop}%
\bibitem [{\citenamefont {Rotondo}\ \emph {et~al.}(2011)\citenamefont
  {Rotondo}, \citenamefont {Rueda}, \citenamefont {Ruffini},\ and\
  \citenamefont {Xue}}]{Rotondo_2011}%
  \BibitemOpen
  \bibfield  {author} {\bibinfo {author} {\bibfnamefont {M.}~\bibnamefont
  {Rotondo}}, \bibinfo {author} {\bibfnamefont {J.~A.}\ \bibnamefont {Rueda}},
  \bibinfo {author} {\bibfnamefont {R.}~\bibnamefont {Ruffini}},\ and\ \bibinfo
  {author} {\bibfnamefont {S.-S.}\ \bibnamefont {Xue}},\ }\bibfield  {title}
  {\bibinfo {title} {{Relativistic Feynman-Metropolis-Teller theory for white
  dwarfs in general relativity}},\ }\href
  {https://doi.org/10.1103/PhysRevD.84.084007} {\bibfield  {journal} {\bibinfo
  {journal} {Physical Review D}\ }\textbf {\bibinfo {volume} {84}},\ \bibinfo
  {pages} {084007} (\bibinfo {year} {2011})},\ \Eprint
  {https://arxiv.org/abs/1012.0154} {arXiv:1012.0154} \BibitemShut {NoStop}%
\bibitem [{\citenamefont {Chamel}\ and\ \citenamefont
  {Fantina}(2015)}]{Chamel_2015}%
  \BibitemOpen
  \bibfield  {author} {\bibinfo {author} {\bibfnamefont {N.}~\bibnamefont
  {Chamel}}\ and\ \bibinfo {author} {\bibfnamefont {A.~F.}\ \bibnamefont
  {Fantina}},\ }\bibfield  {title} {\bibinfo {title} {{Electron capture
  instability in magnetic and nonmagnetic white dwarfs}},\ }\href
  {https://doi.org/10.1103/PhysRevD.92.023008} {\bibfield  {journal} {\bibinfo
  {journal} {Physical Review D}\ }\textbf {\bibinfo {volume} {92}},\ \bibinfo
  {pages} {023008} (\bibinfo {year} {2015})}\BibitemShut {NoStop}%
\bibitem [{\citenamefont {Feeney}\ \emph {et~al.}(2018)\citenamefont {Feeney},
  \citenamefont {Mortlock},\ and\ \citenamefont {Dalmasso}}]{Feeney_2018}%
  \BibitemOpen
  \bibfield  {author} {\bibinfo {author} {\bibfnamefont {S.~M.}\ \bibnamefont
  {Feeney}}, \bibinfo {author} {\bibfnamefont {D.~J.}\ \bibnamefont
  {Mortlock}},\ and\ \bibinfo {author} {\bibfnamefont {N.}~\bibnamefont
  {Dalmasso}},\ }\bibfield  {title} {\bibinfo {title} {{Clarifying the Hubble
  constant tension with a Bayesian hierarchical model of the local distance
  ladder}},\ }\href {https://doi.org/10.1093/mnras/sty418} {\bibfield
  {journal} {\bibinfo  {journal} {Monthly Notices of the Royal Astronomical
  Society}\ }\textbf {\bibinfo {volume} {476}},\ \bibinfo {pages} {3861}
  (\bibinfo {year} {2018})},\ \Eprint {https://arxiv.org/abs/1707.00007}
  {arXiv:1707.00007} \BibitemShut {NoStop}%
\bibitem [{\citenamefont {Bergeron}\ \emph {et~al.}(2019)\citenamefont
  {Bergeron}, \citenamefont {Dufour}, \citenamefont {Fontaine}, \citenamefont
  {Coutu}, \citenamefont {Blouin}, \citenamefont {Genest-Beaulieu},
  \citenamefont {B{\'e}dard},\ and\ \citenamefont {Rolland}}]{Bergeron_2019}%
  \BibitemOpen
  \bibfield  {author} {\bibinfo {author} {\bibfnamefont {P.}~\bibnamefont
  {Bergeron}}, \bibinfo {author} {\bibfnamefont {P.}~\bibnamefont {Dufour}},
  \bibinfo {author} {\bibfnamefont {G.}~\bibnamefont {Fontaine}}, \bibinfo
  {author} {\bibfnamefont {S.}~\bibnamefont {Coutu}}, \bibinfo {author}
  {\bibfnamefont {S.}~\bibnamefont {Blouin}}, \bibinfo {author} {\bibfnamefont
  {C.}~\bibnamefont {Genest-Beaulieu}}, \bibinfo {author} {\bibfnamefont
  {A.}~\bibnamefont {B{\'e}dard}},\ and\ \bibinfo {author} {\bibfnamefont
  {B.}~\bibnamefont {Rolland}},\ }\bibfield  {title} {\bibinfo {title} {{On the
  measurement of fundamental parameters of white dwarfs in the Gaia era}},\
  }\href {https://doi.org/10.3847/1538-4357/ab153a} {\bibfield  {journal}
  {\bibinfo  {journal} {The Astrophysical Journal}\ }\textbf {\bibinfo {volume}
  {876}},\ \bibinfo {pages} {67} (\bibinfo {year} {2019})},\ \Eprint
  {https://arxiv.org/abs/1904.02022} {arXiv:1904.02022} \BibitemShut {NoStop}%
\bibitem [{\citenamefont {Lange}\ \emph {et~al.}(1989)\citenamefont {Lange},
  \citenamefont {Little},\ and\ \citenamefont {Taylor}}]{Lange_1989}%
  \BibitemOpen
  \bibfield  {author} {\bibinfo {author} {\bibfnamefont {K.~L.}\ \bibnamefont
  {Lange}}, \bibinfo {author} {\bibfnamefont {R.~J.~A.}\ \bibnamefont
  {Little}},\ and\ \bibinfo {author} {\bibfnamefont {J.~M.~G.}\ \bibnamefont
  {Taylor}},\ }\bibfield  {title} {\bibinfo {title} {{Robust statistical
  modeling using the $t$ distribution}},\ }\href
  {https://doi.org/10.1080/01621459.1989.10478852} {\bibfield  {journal}
  {\bibinfo  {journal} {Journal of the American Statistical Association}\
  }\textbf {\bibinfo {volume} {84}},\ \bibinfo {pages} {881} (\bibinfo {year}
  {1989})}\BibitemShut {NoStop}%
\bibitem [{\citenamefont {Skilling}(2006)}]{Skilling_2006}%
  \BibitemOpen
  \bibfield  {author} {\bibinfo {author} {\bibfnamefont {J.}~\bibnamefont
  {Skilling}},\ }\bibfield  {title} {\bibinfo {title} {{Nested sampling for
  general Bayesian computation}},\ }\href {https://doi.org/10.1214/06-BA127}
  {\bibfield  {journal} {\bibinfo  {journal} {Bayesian Analysis}\ }\textbf
  {\bibinfo {volume} {1}},\ \bibinfo {pages} {833} (\bibinfo {year}
  {2006})}\BibitemShut {NoStop}%
\bibitem [{\citenamefont {Higson}\ \emph {et~al.}(2019)\citenamefont {Higson},
  \citenamefont {Handley}, \citenamefont {Hobson},\ and\ \citenamefont
  {Lasenby}}]{Higson_2019}%
  \BibitemOpen
  \bibfield  {author} {\bibinfo {author} {\bibfnamefont {E.}~\bibnamefont
  {Higson}}, \bibinfo {author} {\bibfnamefont {W.}~\bibnamefont {Handley}},
  \bibinfo {author} {\bibfnamefont {M.}~\bibnamefont {Hobson}},\ and\ \bibinfo
  {author} {\bibfnamefont {A.}~\bibnamefont {Lasenby}},\ }\bibfield  {title}
  {\bibinfo {title} {{Dynamic nested sampling: an improved algorithm for
  parameter estimation and evidence calculation}},\ }\href
  {https://doi.org/10.1007/s11222-018-9844-0} {\bibfield  {journal} {\bibinfo
  {journal} {Statistics and Computing}\ }\textbf {\bibinfo {volume} {29}},\
  \bibinfo {pages} {891} (\bibinfo {year} {2019})},\ \Eprint
  {https://arxiv.org/abs/1704.03459} {arXiv:1704.03459} \BibitemShut {NoStop}%
\bibitem [{\citenamefont {Speagle}(2020)}]{Speagle_2020}%
  \BibitemOpen
  \bibfield  {author} {\bibinfo {author} {\bibfnamefont {J.~S.}\ \bibnamefont
  {Speagle}},\ }\bibfield  {title} {\bibinfo {title} {{dynesty: a dynamic
  nested sampling package for estimating Bayesian posteriors and evidences}},\
  }\href {https://doi.org/10.1093/mnras/staa278} {\bibfield  {journal}
  {\bibinfo  {journal} {Monthly Notices of the Royal Astronomical Society}\
  }\textbf {\bibinfo {volume} {493}},\ \bibinfo {pages} {3132} (\bibinfo {year}
  {2020})},\ \Eprint {https://arxiv.org/abs/1904.02180} {arXiv:1904.02180}
  \BibitemShut {NoStop}%
\bibitem [{\citenamefont {{Koposov}}\ and\ \citenamefont
  {{Speagle}}(2026)}]{Koposov_dynesty}%
  \BibitemOpen
  \bibfield  {author} {\bibinfo {author} {\bibfnamefont {S.~E.}\ \bibnamefont
  {{Koposov}}}\ and\ \bibinfo {author} {\bibfnamefont {J.~S.}\ \bibnamefont
  {{Speagle}}},\ }\href {https://doi.org/10.5281/zenodo.3348367} {\bibinfo
  {title} {{dynesty: a dynamic nested sampling package for computing Bayesian
  posteriors and evidences}}},\ \bibinfo {howpublished} {Zenodo} (\bibinfo
  {year} {2026})\BibitemShut {NoStop}%
\bibitem [{\citenamefont {Ellis}\ \emph {et~al.}(2018)\citenamefont {Ellis},
  \citenamefont {H{\"u}tsi}, \citenamefont {Kannike}, \citenamefont {Marzola},
  \citenamefont {Raidal},\ and\ \citenamefont {Vaskonen}}]{Ellis_2018}%
  \BibitemOpen
  \bibfield  {author} {\bibinfo {author} {\bibfnamefont {J.}~\bibnamefont
  {Ellis}}, \bibinfo {author} {\bibfnamefont {G.}~\bibnamefont {H{\"u}tsi}},
  \bibinfo {author} {\bibfnamefont {K.}~\bibnamefont {Kannike}}, \bibinfo
  {author} {\bibfnamefont {L.}~\bibnamefont {Marzola}}, \bibinfo {author}
  {\bibfnamefont {M.}~\bibnamefont {Raidal}},\ and\ \bibinfo {author}
  {\bibfnamefont {V.}~\bibnamefont {Vaskonen}},\ }\bibfield  {title} {\bibinfo
  {title} {{Dark Matter Effects On Neutron Star Properties}},\ }\href
  {https://doi.org/10.1103/PhysRevD.97.123007} {\bibfield  {journal} {\bibinfo
  {journal} {Physical Review D}\ }\textbf {\bibinfo {volume} {97}},\ \bibinfo
  {pages} {123007} (\bibinfo {year} {2018})},\ \Eprint
  {https://arxiv.org/abs/1804.01418} {arXiv:1804.01418} \BibitemShut {NoStop}%
\bibitem [{\citenamefont {Ivanytskyi}\ \emph {et~al.}(2020)\citenamefont
  {Ivanytskyi}, \citenamefont {Sagun},\ and\ \citenamefont
  {Lopes}}]{Ivanytskyi_2020}%
  \BibitemOpen
  \bibfield  {author} {\bibinfo {author} {\bibfnamefont {O.}~\bibnamefont
  {Ivanytskyi}}, \bibinfo {author} {\bibfnamefont {V.}~\bibnamefont {Sagun}},\
  and\ \bibinfo {author} {\bibfnamefont {I.}~\bibnamefont {Lopes}},\ }\bibfield
   {title} {\bibinfo {title} {{Neutron stars: New constraints on asymmetric
  dark matter}},\ }\href {https://doi.org/10.1103/PhysRevD.102.063028}
  {\bibfield  {journal} {\bibinfo  {journal} {Physical Review D}\ }\textbf
  {\bibinfo {volume} {102}},\ \bibinfo {pages} {063028} (\bibinfo {year}
  {2020})},\ \Eprint {https://arxiv.org/abs/1910.09925} {arXiv:1910.09925}
  \BibitemShut {NoStop}%
\bibitem [{\citenamefont {B{\'e}dard}\ \emph {et~al.}(2017)\citenamefont
  {B{\'e}dard}, \citenamefont {Bergeron},\ and\ \citenamefont
  {Fontaine}}]{Bedard_2017}%
  \BibitemOpen
  \bibfield  {author} {\bibinfo {author} {\bibfnamefont {A.}~\bibnamefont
  {B{\'e}dard}}, \bibinfo {author} {\bibfnamefont {P.}~\bibnamefont
  {Bergeron}},\ and\ \bibinfo {author} {\bibfnamefont {G.}~\bibnamefont
  {Fontaine}},\ }\bibfield  {title} {\bibinfo {title} {{Measurements of
  Physical Parameters of White Dwarfs: A Test of the Mass--Radius Relation}},\
  }\href {https://doi.org/10.3847/1538-4357/aa8bb6} {\bibfield  {journal}
  {\bibinfo  {journal} {The Astrophysical Journal}\ }\textbf {\bibinfo {volume}
  {848}},\ \bibinfo {pages} {11} (\bibinfo {year} {2017})},\ \Eprint
  {https://arxiv.org/abs/1709.02324} {arXiv:1709.02324} \BibitemShut {NoStop}%
\bibitem [{\citenamefont {Parsons}\ \emph {et~al.}(2017)\citenamefont
  {Parsons}, \citenamefont {G{\"a}nsicke}, \citenamefont {Marsh}, \citenamefont
  {Ashley}, \citenamefont {Bours}, \citenamefont {Breedt}, \citenamefont
  {Burleigh}, \citenamefont {Copperwheat}, \citenamefont {Dhillon},
  \citenamefont {Green}, \citenamefont {Hardy}, \citenamefont {Hermes},
  \citenamefont {Irawati}, \citenamefont {Kerry}, \citenamefont {Littlefair},
  \citenamefont {McAllister}, \citenamefont {Rattanasoon}, \citenamefont
  {Rebassa-Mansergas}, \citenamefont {Sahman},\ and\ \citenamefont
  {Schreiber}}]{Parsons_2017}%
  \BibitemOpen
  \bibfield  {author} {\bibinfo {author} {\bibfnamefont {S.~G.}\ \bibnamefont
  {Parsons}}, \bibinfo {author} {\bibfnamefont {B.~T.}\ \bibnamefont
  {G{\"a}nsicke}}, \bibinfo {author} {\bibfnamefont {T.~R.}\ \bibnamefont
  {Marsh}}, \bibinfo {author} {\bibfnamefont {R.~P.}\ \bibnamefont {Ashley}},
  \bibinfo {author} {\bibfnamefont {M.~C.~P.}\ \bibnamefont {Bours}}, \bibinfo
  {author} {\bibfnamefont {E.}~\bibnamefont {Breedt}}, \bibinfo {author}
  {\bibfnamefont {M.~R.}\ \bibnamefont {Burleigh}}, \bibinfo {author}
  {\bibfnamefont {C.~M.}\ \bibnamefont {Copperwheat}}, \bibinfo {author}
  {\bibfnamefont {V.~S.}\ \bibnamefont {Dhillon}}, \bibinfo {author}
  {\bibfnamefont {M.}~\bibnamefont {Green}}, \bibinfo {author} {\bibfnamefont
  {L.~K.}\ \bibnamefont {Hardy}}, \bibinfo {author} {\bibfnamefont {J.~J.}\
  \bibnamefont {Hermes}}, \bibinfo {author} {\bibfnamefont {P.}~\bibnamefont
  {Irawati}}, \bibinfo {author} {\bibfnamefont {P.}~\bibnamefont {Kerry}},
  \bibinfo {author} {\bibfnamefont {S.~P.}\ \bibnamefont {Littlefair}},
  \bibinfo {author} {\bibfnamefont {M.~J.}\ \bibnamefont {McAllister}},
  \bibinfo {author} {\bibfnamefont {S.}~\bibnamefont {Rattanasoon}}, \bibinfo
  {author} {\bibfnamefont {A.}~\bibnamefont {Rebassa-Mansergas}}, \bibinfo
  {author} {\bibfnamefont {D.~I.}\ \bibnamefont {Sahman}},\ and\ \bibinfo
  {author} {\bibfnamefont {M.~R.}\ \bibnamefont {Schreiber}},\ }\bibfield
  {title} {\bibinfo {title} {{Testing the white dwarf mass--radius relationship
  with eclipsing binaries}},\ }\href {https://doi.org/10.1093/mnras/stx1522}
  {\bibfield  {journal} {\bibinfo  {journal} {Monthly Notices of the Royal
  Astronomical Society}\ }\textbf {\bibinfo {volume} {470}},\ \bibinfo {pages}
  {4473} (\bibinfo {year} {2017})},\ \Eprint {https://arxiv.org/abs/1706.05016}
  {arXiv:1706.05016} \BibitemShut {NoStop}%
\bibitem [{\citenamefont {Zhang}\ \emph {et~al.}(2025)\citenamefont {Zhang},
  \citenamefont {Li}, \citenamefont {Zhang}, \citenamefont {Shen},\ and\
  \citenamefont {Zhang}}]{Zhang_2025}%
  \BibitemOpen
  \bibfield  {author} {\bibinfo {author} {\bibfnamefont {N.-B.}\ \bibnamefont
  {Zhang}}, \bibinfo {author} {\bibfnamefont {B.-A.}\ \bibnamefont {Li}},
  \bibinfo {author} {\bibfnamefont {J.-Y.}\ \bibnamefont {Zhang}}, \bibinfo
  {author} {\bibfnamefont {W.-N.}\ \bibnamefont {Shen}},\ and\ \bibinfo
  {author} {\bibfnamefont {H.}~\bibnamefont {Zhang}},\ }\bibfield  {title}
  {\bibinfo {title} {{Illuminating Dark Matter Admixed in Neutron Stars with
  Simultaneous Mass--Radius Constraints}},\ }\href
  {https://doi.org/10.3390/sym17101669} {\bibfield  {journal} {\bibinfo
  {journal} {Symmetry}\ }\textbf {\bibinfo {volume} {17}},\ \bibinfo {pages}
  {1669} (\bibinfo {year} {2025})},\ \Eprint {https://arxiv.org/abs/2509.07767}
  {arXiv:2509.07767} \BibitemShut {NoStop}%
\bibitem [{\citenamefont {Arvikar}\ \emph {et~al.}(2025)\citenamefont
  {Arvikar}, \citenamefont {Gautam}, \citenamefont {Venneti},\ and\
  \citenamefont {Banik}}]{Arvikar_2025}%
  \BibitemOpen
  \bibfield  {author} {\bibinfo {author} {\bibfnamefont {P.}~\bibnamefont
  {Arvikar}}, \bibinfo {author} {\bibfnamefont {S.}~\bibnamefont {Gautam}},
  \bibinfo {author} {\bibfnamefont {A.}~\bibnamefont {Venneti}},\ and\ \bibinfo
  {author} {\bibfnamefont {S.}~\bibnamefont {Banik}},\ }\bibfield  {title}
  {\bibinfo {title} {{Exploring fermionic dark matter admixed neutron stars in
  the light of astrophysical observations}},\ }\href
  {https://doi.org/10.1103/kwwx-54wq} {\bibfield  {journal} {\bibinfo
  {journal} {Physical Review D}\ }\textbf {\bibinfo {volume} {112}},\ \bibinfo
  {pages} {023021} (\bibinfo {year} {2025})},\ \Eprint
  {https://arxiv.org/abs/2506.20736} {arXiv:2506.20736} \BibitemShut {NoStop}%
\bibitem [{\citenamefont {Sandin}\ and\ \citenamefont
  {Ciarcelluti}(2009)}]{Sandin_2009}%
  \BibitemOpen
  \bibfield  {author} {\bibinfo {author} {\bibfnamefont {F.}~\bibnamefont
  {Sandin}}\ and\ \bibinfo {author} {\bibfnamefont {P.}~\bibnamefont
  {Ciarcelluti}},\ }\bibfield  {title} {\bibinfo {title} {{Effects of mirror
  dark matter on neutron stars}},\ }\href
  {https://doi.org/10.1016/j.astropartphys.2009.09.005} {\bibfield  {journal}
  {\bibinfo  {journal} {Astroparticle Physics}\ }\textbf {\bibinfo {volume}
  {32}},\ \bibinfo {pages} {278} (\bibinfo {year} {2009})},\ \Eprint
  {https://arxiv.org/abs/0809.2942} {arXiv:0809.2942} \BibitemShut {NoStop}%
\bibitem [{\citenamefont {Li}\ \emph {et~al.}(2012)\citenamefont {Li},
  \citenamefont {Huang},\ and\ \citenamefont {Xu}}]{Li_2012}%
  \BibitemOpen
  \bibfield  {author} {\bibinfo {author} {\bibfnamefont {A.}~\bibnamefont
  {Li}}, \bibinfo {author} {\bibfnamefont {F.}~\bibnamefont {Huang}},\ and\
  \bibinfo {author} {\bibfnamefont {R.-X.}\ \bibnamefont {Xu}},\ }\bibfield
  {title} {\bibinfo {title} {{Too massive neutron stars: The role of dark
  matter?}},\ }\href {https://doi.org/10.1016/j.astropartphys.2012.07.006}
  {\bibfield  {journal} {\bibinfo  {journal} {Astroparticle Physics}\ }\textbf
  {\bibinfo {volume} {37}},\ \bibinfo {pages} {70} (\bibinfo {year} {2012})},\
  \Eprint {https://arxiv.org/abs/1208.3722} {arXiv:1208.3722} \BibitemShut
  {NoStop}%
\bibitem [{\citenamefont {Xiang}\ \emph {et~al.}(2014)\citenamefont {Xiang},
  \citenamefont {Jiang}, \citenamefont {Zhang},\ and\ \citenamefont
  {Yang}}]{Xiang_2014}%
  \BibitemOpen
  \bibfield  {author} {\bibinfo {author} {\bibfnamefont {Q.-F.}\ \bibnamefont
  {Xiang}}, \bibinfo {author} {\bibfnamefont {W.-Z.}\ \bibnamefont {Jiang}},
  \bibinfo {author} {\bibfnamefont {D.-R.}\ \bibnamefont {Zhang}},\ and\
  \bibinfo {author} {\bibfnamefont {R.-Y.}\ \bibnamefont {Yang}},\ }\bibfield
  {title} {\bibinfo {title} {{Effects of fermionic dark matter on properties of
  neutron stars}},\ }\href {https://doi.org/10.1103/PhysRevC.89.025803}
  {\bibfield  {journal} {\bibinfo  {journal} {Physical Review C}\ }\textbf
  {\bibinfo {volume} {89}},\ \bibinfo {pages} {025803} (\bibinfo {year}
  {2014})},\ \Eprint {https://arxiv.org/abs/1305.7354} {arXiv:1305.7354}
  \BibitemShut {NoStop}%
\bibitem [{\citenamefont {Chan}\ \emph {et~al.}(2022)\citenamefont {Chan},
  \citenamefont {Chu},\ and\ \citenamefont {Leung}}]{Chan_2022}%
  \BibitemOpen
  \bibfield  {author} {\bibinfo {author} {\bibfnamefont {H.-S.}\ \bibnamefont
  {Chan}}, \bibinfo {author} {\bibfnamefont {M.-c.}\ \bibnamefont {Chu}},\ and\
  \bibinfo {author} {\bibfnamefont {S.-C.}\ \bibnamefont {Leung}},\ }\bibfield
  {title} {\bibinfo {title} {{Dark Matter--admixed Rotating White Dwarfs as
  Peculiar Compact Objects}},\ }\href
  {https://doi.org/10.3847/1538-4357/aca09b} {\bibfield  {journal} {\bibinfo
  {journal} {The Astrophysical Journal}\ }\textbf {\bibinfo {volume} {941}},\
  \bibinfo {pages} {115} (\bibinfo {year} {2022})},\ \Eprint
  {https://arxiv.org/abs/2111.12894} {arXiv:2111.12894} \BibitemShut {NoStop}%
\bibitem [{\citenamefont {Althaus}\ \emph {et~al.}(2023)\citenamefont
  {Althaus}, \citenamefont {C{\'o}rsico}, \citenamefont {Camisassa},
  \citenamefont {Torres}, \citenamefont {Gil-Pons}, \citenamefont
  {Rebassa-Mansergas},\ and\ \citenamefont {Raddi}}]{Althaus_2023}%
  \BibitemOpen
  \bibfield  {author} {\bibinfo {author} {\bibfnamefont {L.~G.}\ \bibnamefont
  {Althaus}}, \bibinfo {author} {\bibfnamefont {A.~H.}\ \bibnamefont
  {C{\'o}rsico}}, \bibinfo {author} {\bibfnamefont {M.~E.}\ \bibnamefont
  {Camisassa}}, \bibinfo {author} {\bibfnamefont {S.}~\bibnamefont {Torres}},
  \bibinfo {author} {\bibfnamefont {P.}~\bibnamefont {Gil-Pons}}, \bibinfo
  {author} {\bibfnamefont {A.}~\bibnamefont {Rebassa-Mansergas}},\ and\
  \bibinfo {author} {\bibfnamefont {R.}~\bibnamefont {Raddi}},\ }\bibfield
  {title} {\bibinfo {title} {Carbon--oxygen ultra-massive white dwarfs in
  general relativity},\ }\href {https://doi.org/10.1093/mnras/stad1720}
  {\bibfield  {journal} {\bibinfo  {journal} {Monthly Notices of the Royal
  Astronomical Society}\ }\textbf {\bibinfo {volume} {523}},\ \bibinfo {pages}
  {4492} (\bibinfo {year} {2023})}\BibitemShut {NoStop}%
\bibitem [{\citenamefont {Shakeri}\ and\ \citenamefont
  {Karkevandi}(2024)}]{Shakeri_2024}%
  \BibitemOpen
  \bibfield  {author} {\bibinfo {author} {\bibfnamefont {S.}~\bibnamefont
  {Shakeri}}\ and\ \bibinfo {author} {\bibfnamefont {D.~R.}\ \bibnamefont
  {Karkevandi}},\ }\bibfield  {title} {\bibinfo {title} {{Bosonic dark matter
  in light of the NICER precise mass-radius measurements}},\ }\href
  {https://doi.org/10.1103/PhysRevD.109.043029} {\bibfield  {journal} {\bibinfo
   {journal} {Physical Review D}\ }\textbf {\bibinfo {volume} {109}},\ \bibinfo
  {pages} {043029} (\bibinfo {year} {2024})},\ \Eprint
  {https://arxiv.org/abs/2210.17308} {arXiv:2210.17308} \BibitemShut {NoStop}%
\bibitem [{\citenamefont {Carvalho}\ \emph {et~al.}(2026)\citenamefont
  {Carvalho}, \citenamefont {Arba{\~n}il}, \citenamefont {Lacerda},\ and\
  \citenamefont {Coelho}}]{Carvalho_2026}%
  \BibitemOpen
  \bibfield  {author} {\bibinfo {author} {\bibfnamefont {G.~A.}\ \bibnamefont
  {Carvalho}}, \bibinfo {author} {\bibfnamefont {J.~D.~V.}\ \bibnamefont
  {Arba{\~n}il}}, \bibinfo {author} {\bibfnamefont {I.~A.}\ \bibnamefont
  {Lacerda}},\ and\ \bibinfo {author} {\bibfnamefont {J.~G.}\ \bibnamefont
  {Coelho}},\ }\href@noop {} {\bibinfo {title} {{Tidal properties of white
  dwarfs admixed with fermionic dark matter}}} (\bibinfo {year} {2026}),\
  \Eprint {https://arxiv.org/abs/2609.17850} {arXiv:2609.17850 [astro-ph.SR]}
  \BibitemShut {NoStop}%
\bibitem [{\citenamefont {Dickey}(1971)}]{Dickey_1971}%
  \BibitemOpen
  \bibfield  {author} {\bibinfo {author} {\bibfnamefont {J.~M.}\ \bibnamefont
  {Dickey}},\ }\bibfield  {title} {\bibinfo {title} {{The Weighted Likelihood
  Ratio, Linear Hypotheses on Normal Location Parameters}},\ }\href
  {https://doi.org/10.1214/aoms/1177693507} {\bibfield  {journal} {\bibinfo
  {journal} {The Annals of Mathematical Statistics}\ }\textbf {\bibinfo
  {volume} {42}},\ \bibinfo {pages} {204} (\bibinfo {year} {1971})}\BibitemShut
  {NoStop}%
\bibitem [{\citenamefont {Trotta}(2007)}]{Trotta_2007}%
  \BibitemOpen
  \bibfield  {author} {\bibinfo {author} {\bibfnamefont {R.}~\bibnamefont
  {Trotta}},\ }\bibfield  {title} {\bibinfo {title} {{Applications of Bayesian
  model selection to cosmological parameters}},\ }\href
  {https://doi.org/10.1111/j.1365-2966.2007.11738.x} {\bibfield  {journal}
  {\bibinfo  {journal} {Monthly Notices of the Royal Astronomical Society}\
  }\textbf {\bibinfo {volume} {378}},\ \bibinfo {pages} {72} (\bibinfo {year}
  {2007})},\ \Eprint {https://arxiv.org/abs/astro-ph/0504022}
  {arXiv:astro-ph/0504022} \BibitemShut {NoStop}%
\end{thebibliography}%

\end{document}